# Transverse polarization in neuromodulation

Santiago Osorio Jurado[1], Boshuo Wang[2] and Marom Bikson[1]

[1] Department of Biomedical Engineering, The City College of New York, New York, NY 10031, United States of America

[2] Department of Psychiatry and Behavioral Sciences, Duke University, Durham, NC 27710, United States of America

## Abstract

Transverse polarization (TP) and the cable equation (CE) are treated as orthogonal theoretical frameworks, both developed as tractable solutions to the full three-dimensional boundary-value problem of membrane polarization by electrical stimulation.

TP formalism assumes electrotonically compact passive geometric cells or neurite cross-sections and locally uniform electric fields (E-fields). Polarization varies with angle around the membrane, with peaks at the poles proportional to E-field strength and pole-to-pole distance (anode-facing hyperpolarization and cathode-facing depolarization).

CE formalism represents neurons of arbitrary morphology and biophysics as a one-dimensional network of compartments; a single compartment membrane potential excludes TP around neurite cross-sections. The versatility of CE has led to its dominance in neuromodulation modeling.

We explain the basis of TP and divergence of CE. For passive membranes, we establish the biophysical and geometric conditions under which TP and CE converge for both peak polarization and time constants. The polarization dynamics predicted by TP, CE, and full three-dimensional solutions reflect a common interplay between two time constants: the membrane time constant and a dimension-dependent polarization time constant. Divergence between TP and CE for passive membranes emerges under specific stimulation and morphological conditions (e.g., monopolar stimulation near an extended straight cable).

TP accounts for cellular distortion of the applied E-field but predicts negligible distortion for elongated cells. Conversely, CE can incorporate distortion through microscale modeling.

The quasi-uniform-mirror estimate extends the concept of locally uniform E-fields to distributed, electrotonically compact neuronal morphologies, consistent with a unified physical framework (a strength-length relation for a given pulse duration or frequency) encompassing TP, CE, and the full three-dimensional solutions.

# List of symbols and notation

| Symbol | Definition | Units |
| --- | --- | --- |
| *E-field and geometry* | | |
| $E$, $E_{\mathrm{j}}$ | magnitude of the applied E-field and its signed component along principal axis $j$ of an ellipsoid ($j = 1, 2, 3$) | $\mathrm{V\ m^{-1}}$ |
| $x$ | coordinate along the applied E-field direction through the centroid of the cell | m |
| $z$ | coordinate along a neuron or cable | m |
| $\theta$ | angle of a membrane point measured from the positive $x$ axis | rad |
| $d$, $d_j$ | diameter of a sphere, cylinder or cable, or the distance between the poles of another cell shape, and the length of an ellipsoid along principal axis $j$ | m |
| $G$, $G_j$ | geometric factor determined by cell shape and orientation, and its value along principal axis $j$ of an ellipsoid | |
| $u_{\mathrm{j}}$ | coordinate along principal axis $j$, measured from the ellipsoid center | m |
| $n$ | depolarizing factor of an ellipsoid along the axis aligned with the E-field, or index of a spatial mode in section 4.5 | |
| $j$ | index of a principal axis of an ellipsoid, or imaginary unit in equation (45) | |
| $S$ | membrane surface area of a cell or compartment | $\mathrm{m^2}$ |
| $L$ | length of a neuron or cable, or the distance between the poles of an elongated cell along the E-field | m |
| $\mathbf{r}$ | position vector | m |
| $A$ | cross-sectional area perpendicular to the intracellular current path | $\mathrm{m^2}$ |
| $P$ | membrane surface area per unit length along the intracellular current path | m |
| $q$ | membrane surface integral of $\mathrm{x} - \langle \mathrm{x} \rangle$ distal to a cross-section | $\mathrm{m^3}$ |
| $x_n$, $\ell_n$ | contribution of spatial mode $n$ to $x - \langle x \rangle$, and the corresponding signed steady-state polarization distance | m |
| *Potentials* | | |
| $V_{\mathrm{m}}$, $V_{\mathrm{m}}^{1}$, $V_{\mathrm{m}}^{2}$ | change in transmembrane potential induced by the applied E-field, and its values at pole 1 (anode-facing) and pole 2 (cathode-facing) | V |
| $\tilde{V}_{\mathrm{m}}$ | complex steady-state amplitude of $V_{\mathrm{m}}$ in a sinusoidal E-field | V |
| $V_{\mathrm{e}}$, $V_{\mathrm{e}}^{1}$, $V_{\mathrm{e}}^{2}$ | extracellular potential induced by the applied E-field, and its values at poles 1 and 2 | V |
| $V_{\mathrm{i}}$, $V_{\mathrm{i}}^{1}$, $V_{\mathrm{i}}^{2}$ | intracellular potential induced by the applied E-field, and its values at poles 1 and 2 | V |
| $V_{\mathrm{app}}$ | extracellular potential difference between poles 1 and 2 | V |
| $V_{\mathrm{s}}$ | equivalent source potential difference in the integrated lumped circuit | V |
| $V_{\mathrm{e,macro}}$ | extracellular potential predicted by the macroscopic tissue model | V |
| $\delta V_{\mathrm{e,self}}$, $\delta V_{\mathrm{e,neighbors}}$ | distortions of the extracellular potential by the target neuron and by surrounding microanatomical structures | V |
| $\langle \cdot \rangle$ | membrane surface average | |
| $\langle \cdot \rangle_{\mathbf{r},t}$ | spatially weighted average at position $\mathbf{r}$ and time $t$ | |
| *Lumped circuit and cable model* | | |
| $Z_{\mathrm{m}}$ | membrane impedance | $\Omega$ |
| $R_{\mathrm{in}}$, $R_{\mathrm{out}}$ | intracellular and extracellular resistances | $\Omega$ |
| $R_{\mathrm{ax}}$ | intracellular resistance between neighboring compartments of a cable model | $\Omega$ |
| $I_{\mathrm{int}}$, $I_{\mathrm{int}}^{\mathrm{b}}$ | equivalent intracellular current injected into a compartment, and its value at compartment $b$ | A |
| $V_{\mathrm{e}}^{\mathrm{a}}$, $V_{\mathrm{e}}^{\mathrm{b}}$, $V_{\mathrm{e}}^{\mathrm{c}}$ | extracellular potentials at neighboring compartments $a$, $b$ and $c$ of a cable model | V |

| Symbol | Definition | Units |
| --- | --- | --- |
| $V_m^a$, $V_m^b$, $V_m^c$ | transmembrane potentials at neighboring compartments *a*, *b* and *c* of a cable model | V |
| $\lambda$ | space constant of a cable | m |
| $k$ | spatial wavenumber of the activating function along a neuron | $m^{-1}$ |
| *Membrane and fluids* | | |
| $C_m$ | specific membrane capacitance | $F\ m^{-2}$ |
| $R_m$ | specific membrane resistance | $\Omega\ m^2$ |
| $\sigma_i$, $\sigma_e$ | intracellular and extracellular conductivities | $S\ m^{-1}$ |
| *Time and frequency* | | |
| $t$ | time | s |
| $\tau_m$ | membrane time constant | s |
| $\tau_c$, $\tau_{ax}$, $\tau_{neuron}$, $\tau_{g,n}$ | geometric time constants of TP, the CE, the quasi-uniform mirror estimate and spatial mode $n$ | s |
| $\tau_{TP}$, $\tau_{eff}$, $\tau_{eff,compact}$, $\tau_{mirror}$, $\tau_{circuit}$, $\tau_n$ | aggregate time constants of TP, the CE, the CE for an electrotonically compact neurite, the quasi-uniform mirror estimate, the integrated lumped circuit and spatial mode $n$ | s |
| $f$ | frequency of a sinusoidal E-field | Hz |
| $\omega$ | angular frequency of a sinusoidal E-field | $rad\ s^{-1}$ |
| $f_{TP}$, $f_m$, $f_{eff}$, $f_{eff,compact}$, $f_{mirror}$, $f_{circuit}$ | characteristic frequencies corresponding to $\tau_{TP}$, $\tau_m$, $\tau_{eff}$, $\tau_{eff,compact}$, $\tau_{mirror}$ and $\tau_{circuit}$ | Hz |
| $\phi_{TP}$, $\phi_m$, $\phi_{eff,compact}$, $\phi_{mirror}$, $\phi_{circuit}$ | phase lags of TP, terminal polarization in a long neurite, terminal polarization in an electrotonically compact neurite, polarization in the quasi-uniform mirror estimate and polarization in the integrated lumped circuit behind a sinusoidal E-field | rad |

# 1. Introduction

## *1.1. Scope*

We consider applications of extracellular electrical stimulation in which waveforms below 100 kHz (Wang et al 2024) are delivered through electrodes coupled to tissue. Electrical stimulation produces current flow through tissue and associated electric fields. Models of electrical stimulation typically predict the applied extracellular electric field (E-field), defined here as the field in the absence of perturbations by individual cells, and then predict the resulting changes in transmembrane potential. Effects on cellular function are generally assumed to follow from membrane polarization. Although the underlying physical principles (e.g. quasistatic electromagnetics) are well established, accounting for the full complexity and variability of tissues and cells is intractable. The goal of modeling is therefore to develop simple but useful approximations. Two distinct modeling frameworks are used: transverse polarization (TP) and the cable equation (CE). Our goal is to provide a clear but comprehensive account of their respective assumptions and predictions and to contrast them. As CE models dominate contemporary work on neural stimulation and have been extensively reviewed (Basser and Roth 2000, Joucla and Yvert 2012), we devote greater attention to reintroducing TP. Methods for calculating E-fields in tissue are not reviewed here (Wang et al 2024), except in the context of E-field perturbations by individual cells.

### ***1.2. A divided history***

A common description of TP is that the applied E-field produces a change in transmembrane potential that varies around the cell membrane, depolarizing the cathode-facing membrane and hyperpolarizing the anode-facing membrane, while the mean transmembrane potential remains unchanged in the absence of ion channel activation (passive membrane). This description reflects the compact cellular geometries and locally uniform E-fields considered in analytical TP solutions. For a given geometry and E-field orientation, the magnitude of membrane polarization is proportional to the local E-field magnitude and the distance between the membrane poles.

The underlying biophysics has been modeled since the 1950s (Schwan 1957), with early recognition of two distinct time constants governing membrane polarization (section 2.4), the faster process termed “initial polarization” (Krassowska and Neu 1994). Both fast and slow polarization dynamics are encompassed in this classical body of literature. The terminology of *transverse polarization* emerged considerably later, in the context of and in contrast to the CE. The circumstances under which this terminology emerged are illustrative of a conceptual divide between these two bodies of literature that persists today.

Recognizing two largely independent bodies of literature, Meffin et al (2012) distinguished stimulation in the *longitudinal mode* (CE) from the transverse mode, so termed “because it assumes that the transverse current dominates the neural response”. Meffin et al (2012) derived distinct equations governing longitudinal and transverse polarization. Sergeev et al (2013) distinguished *transverse somatic polarization* from *longitudinal neurite polarization,* a distinction based on the structure being polarized, and modeled transverse polarization in the CE formalism.

Cranford et al (2012) accounted for TP in the CE by modeling “a set of 2D ‘transverse’ problems connected by a 1D ‘longitudinal’ problem”, an approach that Wang et al (2018a) expanded in a modified CE. Rather than solving the three-dimensional problem, these approaches incorporate TP solutions for individual neuronal compartments into the one-dimensional CE (section 4.2).

Joucla et al (2014) developed a three-dimensional numerical model that predicts membrane polarization without imposing a distinction between longitudinal and transverse polarization. Neu (2016) derived a three-dimensional analytical solution, noting similarities to “a fiber stimulated by a uniform transverse field” and that “the applicability of the 1D cable model may be more limited than previously considered”. Both three-dimensional approaches are based on the same physics underlying TP and the CE, but their analyses were framed in terms of the limitations of the CE.

The relationship between TP and the CE has been investigated largely by comparing conventional CE models with CE models modified to account for TP or with more complete three-dimensional models used to establish the limits of CE validity (Neu 2016). This framing itself privileges the CE. Our objective here is not to further adjudicate between TP and the CE, but rather to examine the theoretical origins of their divergence. Moreover, we show that, under specific biophysical conditions, these ostensibly distinct modeling frameworks reduce to the same mathematical description of neuronal polarization (section 4.4).

### *1.3. Problem motivation*

A theory of neuromodulation explains “which neuronal elements are stimulated”, a question considered at multiple spatial scales: which regions of the nervous system, which cell types, and which membrane sections of individual cells (Ranck 1975, Holsheimer 2002, Radman et al 2009). Whereas regional selectivity is governed by tissue anatomy and E-field distribution, cellular sensitivity is governed by neuronal morphology and physiology. Central to understanding cellular sensitivity is determining how specific regions of the neuronal membrane are polarized. Both TP and CE theories predict membrane segment polarization by electrical stimulation, assuming cell shapes and membrane properties and an applied E-field.

In CE models, the neuron is reduced to a one-dimensional structure comprising electrically interconnected segments (compartments). Each compartment is assigned a single intracellular potential, extracellular potential, and transmembrane potential. Membrane polarization results from the redistribution of longitudinal intracellular current in response to E-fields between compartments. By assigning a single transmembrane potential to each compartment, the CE excludes the formalism of TP. The interconnected compartments collectively span the extended morphology on the order of millimeters. This dimensional reduction was essential in allowing computationally efficient electrical stimulation modeling of complex neuronal morphologies, non-uniform E-fields, nonlinear membranes, and networks of cells.

TP models predict the spatial variation of transmembrane potential over the surface of a three-dimensional cellular structure. Conventional TP models consider relatively compact cellular structures (e.g. spheroids) or cross-sections of elongated neuronal processes, with characteristic size on the order of ten micrometers. On this scale, the E-field is uniform, hyperpolarizing the membrane at the anode-facing pole and depolarizing it at the cathode-facing pole. When applied locally to an extended neuron, TP models calculate membrane polarization independently of longitudinal electrical coupling to adjacent neuronal compartments.

CE and TP models appear to employ fundamentally different mathematical formalisms, and often their application emphasizes different spatial scales of cellular polarization: the CE conventionally considers electrical coupling across the extended morphology of a neuron, whereas analytical TP solutions consider the spatial distribution of polarization over local membrane surfaces. At this level of description, each appears to neglect the very aspect of membrane polarization that is central to the other. Yet, both the CE and TP are based on the same physics and share many assumptions (e.g. the quasistatic and thin-membrane approximations) and can be applied to the same cellular morphology.

Despite largely shared assumptions and their common objective of predicting membrane polarization by extracellular electrical stimulation, the CE and TP have developed in independent bodies of literature. Understanding the relationship between their predictions, and the conditions under which each provides a useful approximation, is important for a comprehensive theory of neuromodulation.

Early models of cellular polarization by extracellular electrical stimulation were based on what is now termed TP (sections 2.1 to 2.3). Experimental measurements of membrane polarization in approximately spherical cells supported these predictions (Kinosita et al 1988, Hibino et al 1991). During the development of CE models of neuronal stimulation, the contribution of TP was hardly considered and only under limited conditions (McNeal 1976, section 3.1.1) after which its omission became implicit. While TP models of increasing complexity continued to develop in parallel (sections 2.3 and 2.5), CE models came to dominate the neuromodulation literature, supported by experimental measurements in peripheral nerves (Maccabee et al 1993). A number of studies that directly evaluated the one-dimensional assumption of the CE indicate that its impact depends on specific conditions (Schnabel and Struijk 2001, Livshitz et al 2002, Wang et al 2018a, 2018b).

As reviewed here, certain limiting cases and approximations of the CE, including terminal polarization (section 3.1.2) and compact neurons (section 4.4), yield expressions that resemble those derived from TP theory. Although TP is conventionally considered less consequential for neuronal stimulation, the relative contributions of TP and CE polarization depend on the stimulation waveform, cellular morphology, membrane region of interest and mechanisms of stimulation. The differences in charging time constants conventionally associated with TP and the CE reflect the dimensions of the cellular structures considered rather than a fundamental distinction between the two modeling frameworks (sections 2.4 and 3.1.3).

Modern voltage imaging studies of neurons have demonstrated both millisecond (Bikson et al 2004) and submicrosecond charging time constants (Semenov et al 2025). Emerging applications of neuromodulation, including subthreshold stimulation, microscale stimulation (e.g. brain–computer interfaces), microscopic structures and targeting (section 4.3) and high-frequency waveforms (e.g. temporal interference stimulation), motivate a reassessment of the relative importance of TP and CE polarization.

## *1.4. Organization*

Section 2.1 introduces a lumped circuit model to develop intuition for TP and uses the model to describe membrane charging from E-field onset to steady state. Section 2.2 presents analytical solutions for TP of a sphere and a cylinder, and section 2.3 extends these solutions to ellipsoidal and irregularly shaped cells. Section 2.4 describes the time course and frequency dependence of TP. Section 2.5 applies TP solutions to individual neuronal compartments, and section 2.6 examines the assumptions of these solutions.

Section 3.1 introduces the CE and activating function and examines the assumptions and predictions of the CE in relation to TP.

Section 4.1 uses a lumped circuit model to show why TP and CE solutions converge for steady-state and time-dependent membrane polarization. Section 4.2 reviews modified CE models that account for TP and their evaluation against three-dimensional solutions. Section 4.3 examines the treatment of extracellular potential distortion in TP and the CE. Section 4.4 introduces the quasi-uniform mirror estimate and shows how the principles of TP extend to the distributed morphology of an electrotonically compact neuron, unifying models of membrane polarization through a common strength-length relation. Section 4.5 shows that the polarization of a neuron with distributed morphology can be expressed as a superposition of polarization responses across multiple spatial and temporal scales.

# 2. Transverse polarization

## *2.1. TP of a cell in a lumped circuit model*

### *2.1.1. Definitions*

Consider a cell between two parallel-plate electrodes that produce a uniform E-field of magnitude $E$ in the absence of the cell (figure 1(a), left). The $x$ axis passes through the cell centroid in the direction of the E-field, from the anode toward the cathode, and intersects the membrane at two points, the poles: pole 1 faces the anode and pole 2 faces the cathode. The distance between the poles is $d$. The analytical solutions of TP in sections 2.1 to 2.5 assume a passive (linear) membrane with uniform electrical properties, and the intracellular and extracellular media are assumed homogeneous and isotropic (Wang et al 2018a).

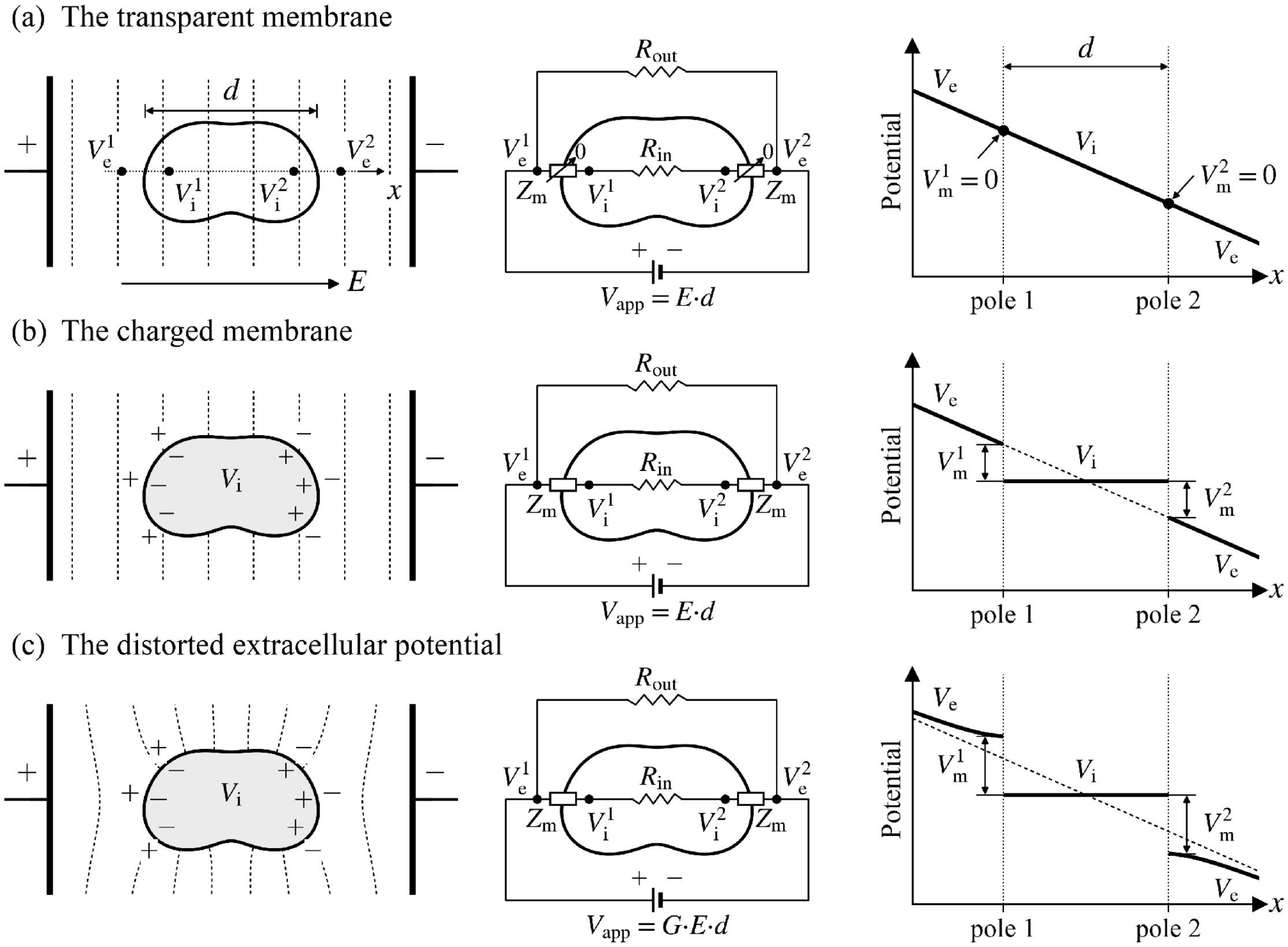

**Figure 1.** Transverse polarization of a cell in an applied E-field of magnitude $E$, uniform in the absence of the cell. Each row shows the cell between electrodes (left), the lumped circuit model (middle) and the extracellular and intracellular potentials, $V_e$ and $V_i$, along the $x$ axis (right). The $x$ axis passes through the cell centroid in the direction of the E-field. Poles 1 and 2 are the anode-facing and cathode-facing intersections of the membrane with the $x$ axis, separated by a distance $d$. Superscripts 1 and 2 identify the respective poles. (a) Transparent membrane immediately after E-field application, with $V_m^1 = V_m^2 = 0$. The potential difference $V_{app} = V_e^1 - V_e^2$ drives current through two parallel paths: through the membrane impedances $Z_m$ and intracellular resistance $R_{in}$ or around the cell through extracellular resistance $R_{out}$. For equal intracellular and extracellular conductivities, $V_i$ follows the linear variation of $V_e$. (b) Charged membrane without distortion of $V_e$. Current through the cell becomes negligible and $V_i$ is uniform. For the symmetric cell, $V_m^1 = -E \cdot d/2$ and $V_m^2 = +E \cdot d/2$. (c) Charged membrane with distortion of $V_e$ by current diverted around the cell. The potential difference increases to $V_{app} = G \cdot E \cdot d$, so that $V_m^1 = -G \cdot E \cdot d/2$ and $V_m^2 = +G \cdot E \cdot d/2$, where $G$ depends on cell shape and orientation. The + and − signs indicate electrode polarity and induced membrane charge. Dashed lines indicate isopotentials (left) and $V_e$ in the absence of the cell (right). Dotted lines mark the $x$ axis and pole positions. Arrows at the poles indicate $V_m$.

$V_e$ and $V_i$ are the changes in the extracellular and intracellular potentials induced by the applied E-field, respectively. Superscripts 1 and 2 denote the values of each potential at poles 1 and 2. The extracellular potential difference between the poles is

$$V_{app} = V_e^1 - V_e^2. \qquad (1)$$

At each pole, the change in transmembrane potential induced by the E-field, $V_m$, is the intracellular potential minus the extracellular potential:

$$\begin{cases} V_{\mathrm{m}}^{1} = V_{\mathrm{i}}^{1} - V_{\mathrm{e}}^{1} \\ V_{\mathrm{m}}^{2} = V_{\mathrm{i}}^{2} - V_{\mathrm{e}}^{2} \end{cases}. \qquad (2)$$

We represent the cell by a lumped circuit model (figure 1, middle), in which the applied potential difference $V_{app}$ drives current through two parallel paths: through the cell via two membrane impedances $Z_m$ at the poles in series with the intracellular resistance $R_{in}$, or around the cell through the extracellular resistance $R_{out}$.

### *2.1.2. The transparent membrane*

Immediately after the E-field is applied, no induced charge has yet accumulated on the membrane (figure 1(a), left), so the induced transmembrane potential is zero at both poles (Krassowska and Neu 1994):

$$V_m^1 = V_m^2 = 0. \qquad (3)$$

At this instant, the membrane is transparent to current (figure 1(a), middle). The linear change in potential imposed by the applied E-field remains undistorted across the cell, assuming equal intracellular and extracellular conductivities, $\sigma_i = \sigma_e$ (figure 1(a), right) (Krassowska and Neu 1994).

### *2.1.3. The charged membrane*

After the charging transient (at steady state), the membrane is polarized, with opposite signs of induced charge on the anode- and cathode-facing sides (figure 1(b), left). At this stage, $Z_m$ is much larger than $R_{out}$, so current through the membrane and cell interior is negligible, as is the potential difference across $R_{in}$ (figure 1(b), middle).

The intracellular potential is then treated as uniform, $V_i^1 = V_i^2 = V_i$ (Krassowska and Neu 1994), and $V_i$ equals the mean of $V_e$ over the membrane (Wang et al 2018a). For a cell with a plane of symmetry through its centroid perpendicular to the E-field (figure 1(b), right), the intracellular potential is the average of the extracellular potentials at the poles:

$$V_i = \frac{V_e^1 + V_e^2}{2}. \qquad (4)$$

For a uniform applied E-field undistorted by the cell (figure 1(b)), the extracellular potential difference between the poles is

$$V_{app} = E \cdot d. \qquad (5)$$

Using the uniform intracellular potential from equation (4), the transmembrane potentials at the poles (figure 1(b), middle) are

$$\begin{cases} V_{\mathrm{m}}^{1} = \dfrac{V_{\mathrm{e}}^{1} + V_{\mathrm{e}}^{2}}{2} - V_{\mathrm{e}}^{1} = -\dfrac{V_{\mathrm{app}}}{2} = -\dfrac{E \cdot d}{2} \\ V_{\mathrm{m}}^{2} = \dfrac{V_{\mathrm{e}}^{1} + V_{\mathrm{e}}^{2}}{2} - V_{\mathrm{e}}^{2} = +\dfrac{V_{\mathrm{app}}}{2} = +\dfrac{E \cdot d}{2} \end{cases}. \qquad (6)$$

Positive $V_m$ denotes depolarization from rest, whereas negative $V_m$ denotes hyperpolarization. Intuitively, the applied voltage ($V_{app}$) is divided between the membranes at each pole (figure 1(b), right). The polarization is proportional to the applied E-field and the cell diameter.

### *2.1.4. The distorted extracellular potential*

The induced membrane charge distorts $V_e$, diverting current around the cell (figure 1(c), left). This distortion increases $V_{app}$ by a geometric factor $G$ (Krassowska and Neu 1994, Wang et al 2018a), so that

$$V_{app} = G \cdot E \cdot d. \qquad (7)$$

For the symmetric cell (figure 1(c), middle),

$$\begin{cases} V_{\mathrm{m}}^{1} = -\dfrac{V_{\mathrm{app}}}{2} = -\dfrac{G \cdot E \cdot d}{2} \\ V_{\mathrm{m}}^{2} = +\dfrac{V_{\mathrm{app}}}{2} = +\dfrac{G \cdot E \cdot d}{2} \end{cases}. \qquad (8)$$

The distortion effectively increases the membrane polarization at the poles (figure 1(c), right). The lumped circuit model cannot determine $G$, which depends on the shape and orientation of the cell relative to the E-field (Krassowska and Neu 1994). Using $G = 1$ recovers equation (6), corresponding to the undistorted extracellular potential.

## ***2.2. Steady-state TP of a sphere and a cylinder***

The lumped circuit model represents $V_m$ only at the two poles and cannot predict geometry-dependent variations. Analytical solutions of TP exist for simple cell geometries and give $V_m$ over the entire membrane. For a sphere or an infinitely long cylinder (with the cylinder axis perpendicular to the E-field), these solutions (Cartee and Plonsey 1992, Wang et al 2018a) give the angular variation of $V_m$, with the angle $\theta$ measured counterclockwise from the positive $x$ axis (figure 2(a)):

$$V_m(\theta) = G \cdot E \cdot \frac{d}{2} \cdot cos(\theta) \cdot \frac{1}{1 + \frac{d}{2R_m}\left(\frac{1}{\sigma_i} + \frac{G-1}{\sigma_e}\right)}. \qquad (9)$$

The intracellular conductivity is $\sigma_i$ and the extracellular conductivity is $\sigma_e$. The membrane impedance $Z_m$ of section 2.1 is represented by a specific membrane resistance $R_m$ and capacitance $C_m$ in parallel. At steady state, only $R_m$ contributes to the membrane impedance. Here, $G = 1.5$ for a sphere (Schwan 1983) and $G = 2$ for a cylinder (Krassowska and Neu 1994), and $V_m$ is proportional to a cosine function (figure 2(b)).

When $R_m$ is large, equation (9) reduces to

$$V_m(\theta) \approx G \cdot E \cdot \frac{d}{2} \cdot cos(\theta). \quad (10)$$

For typical neuronal parameters, equation (10) differs from equation (9) by less than 0.01% (Wang et al 2018a).

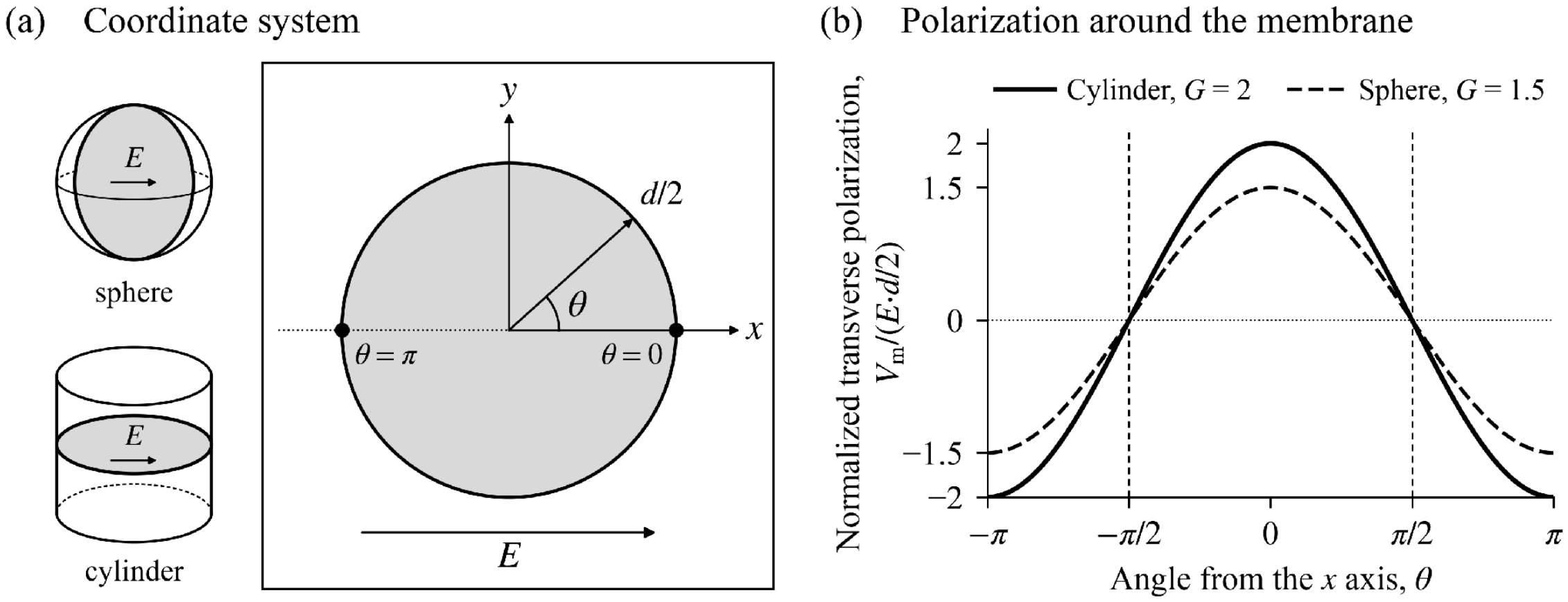

**Figure 2.** Transverse polarization of a sphere and a cylinder. (a) Coordinate system. Gray discs represent cross-sections of the sphere and cylinder containing the E-field. The coordinate system defines the angle $\theta$, measured counterclockwise from the positive $x$ axis, with pole 2 at $\theta = 0$ and pole 1 at $\theta = \pi$. The radius is $d/2$. (b) Steady-state $V_m$ around the membrane, normalized by $E \cdot d/2$. The magnitude is greatest at the poles, with depolarization on the cathode-facing side and hyperpolarization on the anode-facing side. The membrane-average $V_m$ is zero. Dotted lines indicate the $x$ axis (a) and $V_m = 0$ (b). Dashed lines indicate $\theta = \pm\pi/2$ (b).

### *2.3. TP of ellipsoidal and irregularly shaped cells*

Analytical solutions for TP have also been extended to ellipsoidal cells. When a principal axis of an ellipsoid is aligned with the E-field, the geometric factor is determined by the depolarizing factor $n$ along that axis (Fricke 1953):

$$G = \frac{1}{1-n}. \quad (11)$$

The value of $n$ lies between 0 and 1 and depends on cell shape (Gimsa and Wachner 2001). For a highly elongated prolate spheroid with its long axis aligned with the E-field, $n$ approaches 0 and $G$ approaches 1. For an oblate spheroid with its short axis one fifth as long as the other two axes and aligned with the E-field, $n$ is approximately 0.75 and $G$ is approximately 4 (Osborn 1945, Valič et al 2003). The values $n = 1/3$ for a sphere and $n = 1/2$ for a cylinder correspond to $G = 1.5$ and $G = 2$, respectively (section 2.2).

For an ellipsoid at an arbitrary orientation relative to a uniform E-field, the contributions along all three principal axes determine TP (Gimsa and Wachner 2001):

$$V_m(u_1, u_2, u_3) = \sum_{j=1}^{3} G_j \cdot E_j \cdot u_j \cdot \frac{1}{1+\frac{d_j}{2R_m}(\frac{1}{\sigma_i}+\frac{G_j-1}{\sigma_e})}. \quad (12a)$$

Here, $u_j$ is the coordinate of a membrane point along principal axis $j$ from the center, $E_j$ is the signed E-field component along that axis, $d_j$ is the length of the ellipsoid along that axis and $G_j$ is the corresponding geometric factor. When $R_m$ is large, equation (12a) reduces to

$$V_m(u_1, u_2, u_3) \approx \sum_{j=1}^{3} G_j \cdot E_j \cdot u_j. \quad (12b)$$

The peak polarization need not occur at the poles, although diametrically opposite membrane points have equal and opposite $V_m$.

For asymmetric cells, peak depolarization and hyperpolarization may have different magnitudes. The underlying biophysics of TP applies to cells of arbitrary shape whose dimensions are small compared with the space constant (Krassowska and Neu 1994), but irregular geometries generally require numerical calculations, such as boundary-integral methods for equal intracellular and extracellular conductivities (Klee and Plonsey 1972) or finite-element methods (Pucihar et al 2006).

### *2.4. Time constants and TP step response*

An applied E-field produces TP governed by two time constants, $\tau_c$ and $\tau_m$ (Krassowska and Neu 1994). The cellular time constant $\tau_c$ depends on cell geometry, the membrane capacitance $C_m$ and the intracellular and extracellular conductivities ($\sigma_i$, $\sigma_e$). For a sphere and a cylinder (section 2.2), $\tau_c$ is

$$\tau_c = \frac{d}{2} \cdot C_m \cdot \left(\frac{1}{\sigma_i} + \frac{G-1}{\sigma_e}\right). \quad (13a)$$

The membrane time constant $\tau_m$ (space-clamped time constant) is determined by the resistance and capacitance of a membrane patch, $R_m$ and $C_m$ (Cartee and Plonsey 1992):

$$\tau_m = R_m \cdot C_m. \quad (13b)$$

The solution to the time-dependent TP problem is characterized by a single time constant $\tau_{TP}$, which depends on both $\tau_c$ and $\tau_m$ (Krassowska and Neu 1994, Wang et al 2018a):

$$\frac{1}{\tau_{TP}} = \frac{1}{\tau_c} + \frac{1}{\tau_m}. \quad (13c)$$

We refer to $\tau_c$ as a geometric time constant, set by cell dimensions, $C_m$ and the conductivities, and to $\tau_{TP}$ as an aggregate time constant. The TP time constant is thus always shorter than either constituent time constant and approaches the shorter of the two when they differ substantially. Typical values of $\tau_m$ range from 1 to 10 ms at rest, whereas $\tau_c$ can range from 0.1 to 1 µs (Semenov et al 2025, 2026). In such cases, $\tau_{TP}$ approaches $\tau_c$, so membrane polarization approaches steady state on a much shorter time scale than $\tau_m$. This separation of time scales is inherent to TP, whereas the specific values of $\tau_c$ and $\tau_m$ depend on cell dimensions and biophysical properties, including the distortion of the extracellular potential.

With these time constants, equation (9) can be written as

$$V_m(\theta) = G \cdot E \cdot \frac{d}{2} \cdot cos(\theta) \cdot \left(1 - \frac{\tau_{TP}}{\tau_m}\right). \quad (14)$$

The factor $1 - \tau_{TP}/\tau_m$ accounts for the reduction in steady-state TP due to finite membrane resistance.

For an E-field of magnitude $E$ applied as a step function, the TP response is (Cartee and Plonsey 1992, Wang et al 2018a)

$$V_m(\theta, t) = G \cdot E \cdot \frac{d}{2} \cdot cos(\theta) \cdot \left(1 - \frac{\tau_{TP}}{\tau_m}\right) \cdot \left(1 - e^{-t/\tau_{TP}}\right). \quad (15a)$$

When $R_m$ is large, equation (15a) reduces to

$$V_m(\theta, t) \approx G \cdot E \cdot \frac{d}{2} \cdot cos(\theta) \cdot \left(1 - e^{-t/\tau_{TP}}\right). \quad (15b)$$

TP reaches approximately 63% of its steady-state magnitude after one $\tau_{TP}$ and more than 99% after five $\tau_{TP}$.

### *2.4.1. Response to sinusoidal E-fields*

For a sinusoidal E-field $E \cos(2\pi f t)$ along the $x$ axis, $V_m$ oscillates at frequency $f$ with a phase lag $\phi_{TP} = \arctan(f/f_{TP})$, where $f_{TP} = 1/(2\pi\tau_{TP})$ is the characteristic frequency of TP. The sinusoidal steady-state response can be expressed as (Grosse and Schwan 1992, Gimsa and Wachner 1999, 2001)

$$V_m(\theta, t) = G \cdot E \cdot \frac{d}{2} \cdot \cos(\theta) \cdot \left(1 - \frac{\tau_{TP}}{\tau_m}\right) \cdot \frac{\cos(2\pi f t - \phi_{TP})}{\sqrt{1 + (f/f_{TP})^2}}. \quad (16a)$$

When $R_m$ is large, equation (16a) reduces to

$$V_m(\theta, t) \approx G \cdot E \cdot \frac{d}{2} \cdot \cos(\theta) \cdot \frac{\cos(2\pi f t - \phi_{TP})}{\sqrt{1 + (f/f_{TP})^2}}. \quad (16b)$$

As frequency increases, the magnitude of TP decreases and the phase lag increases. At $f = f_{TP}$, the amplitude is $1/\sqrt{2}$ (approximately 0.71) of its value at $f = 0$.

Neglecting the ratio $\tau_{TP}/\tau_m$ in equations (15a) and (16a) yields generalized forms of Schwan’s equation commonly encountered in the literature (Grosse and Schwan 1992, Gimsa and Wachner 2001, Kotnik 2016).

These solutions are consistent with experimental measurements under conditions matching the assumptions of TP, namely, an isolated, approximately spherical cell in a homogeneous medium exposed to a locally uniform E-field (Kinosita et al 1988, Hibino et al 1993, Semenov et al 2026).

### *2.5. TP of isolated segments in neurons*

The analytical solutions for simple cell geometries can be applied locally to neurons of complex morphology. The geometry of a neuron can be represented by connected spheres and cylinders (section 2.2), each referred to as a compartment. Models of TP approximate the soma and synaptic boutons as spheres and axonal segments as cylinders (Wang et al 2018a).

By treating the applied E-field as uniform over each compartment, the analytical solutions of section 2.2 can be applied locally throughout the neuron (figure 3(a)). For both cylindrical and spherical compartments, the distribution of TP can be represented in a cross-section containing the E-field (Wang et al 2018a). In this formulation, TP is calculated independently for each compartment. Extending this formulation to electrically coupled compartments requires accounting for current flow between compartments. For cylindrical compartments, the circumferential variation of $V_m$ in each cross-section is represented by a two-dimensional transverse problem (Cranford et al 2012, Wang et al 2018a). The name transverse polarization arose from this decomposition, although TP theory is not restricted to the circumferential variation of $V_m$ (section 1.2).

This application of TP solutions is consistent with measurements in isolated hippocampal neurons in a highly conductive medium ($\sigma_e = 1.64 \text{ S m}^{-1}$) exposed to short pulses (2 μs) or high-frequency sinusoidal E-fields (2 kHz) (Semenov et al 2025).

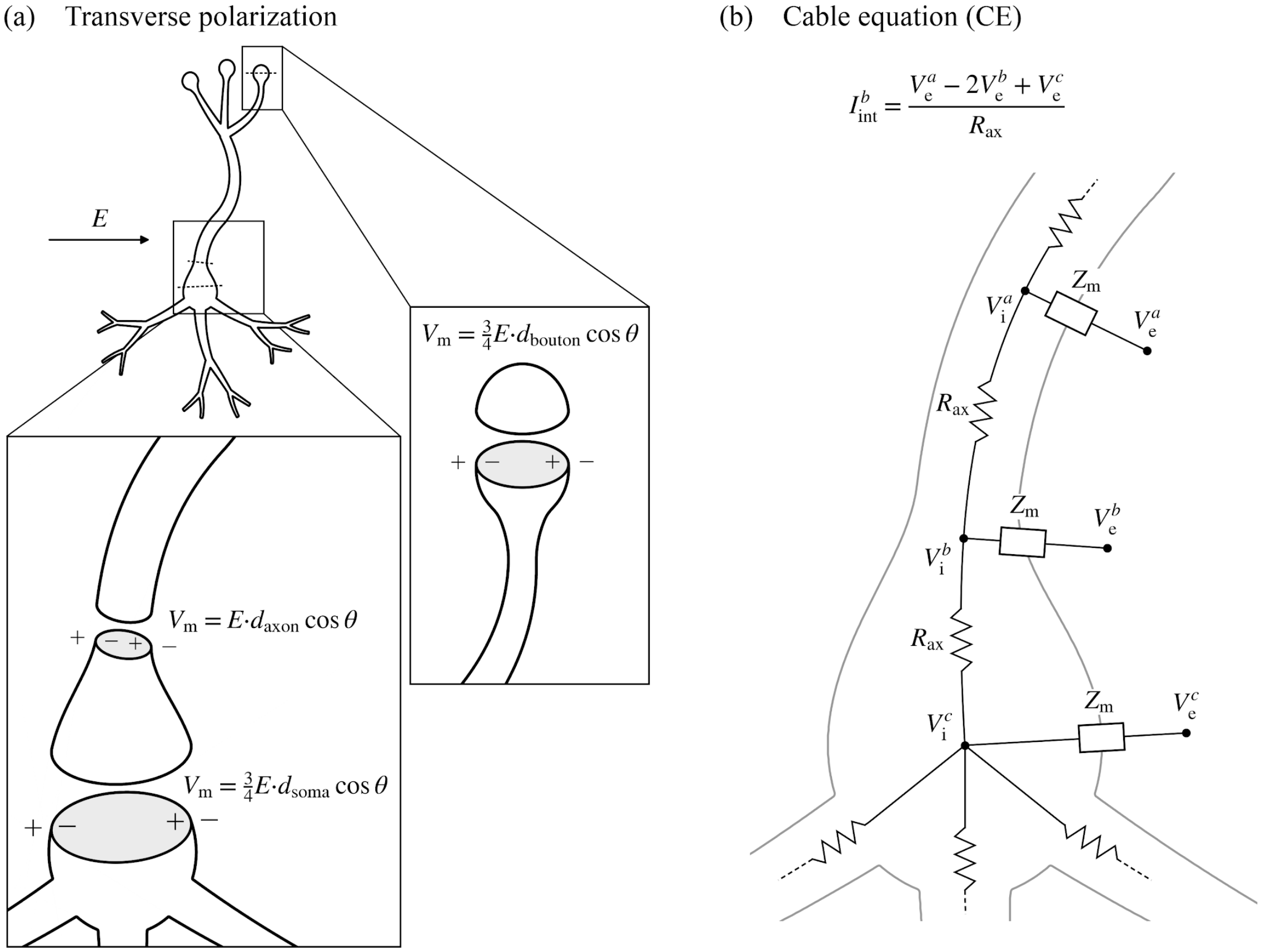

**Figure 3.** Transverse polarization and the cable model of a neuron exposed to a uniform E-field of magnitude $E$. (a) TP of the axon, soma and bouton. Enlarged views show cross-sections of the compartments and the corresponding steady-state distributions of $V_m$. The axon is approximated as a long cylinder with its axis perpendicular to the E-field ($G = 2$) and the soma and bouton as spheres ($G = 1.5$), with diameters $d_{axon}$, $d_{soma}$ and $d_{bouton}$, respectively. The + and − signs indicate induced membrane charge. (b) Cable model of the neuron. Nodes $a$, $b$ and $c$ represent compartments of the axon, axon hillock and soma, respectively. Axial resistance $R_{ax}$ connects neighboring intracellular nodes, and membrane impedance $Z_m$ connects each intracellular node to one extracellular node. The equation expresses the equivalent intracellular current at node $b$. Dashed lines indicate the locations of the cross-sections (a) and cable continuations (b).

## ***2.6. Assumptions of TP solutions***

The TP solutions (sections 2.1 to 2.5) rest on five assumptions: the quasistatic and thin-membrane approximations, cellular compactness with idealized geometry, a locally uniform E-field, and an isolated cell.

### *2.6.1. Quasistatic approximation*

The TP solutions use the quasistatic approximation as applied in neuromodulation, which comprises four assumptions (Wang et al 2024). First, electromagnetic wave propagation and self-induction are neglected. This holds when the cell is much smaller than both the electromagnetic wavelength and the skin depth (Wang et al 2024). Second, the intracellular and extracellular media are assumed linear, with electrical properties independent of E-field amplitude and current (Wang et al 2024). Third, the media are assumed purely resistive, so displacement currents in these media are neglected while membrane capacitance is retained (Krassowska and Neu 1994). For a cell of radius 10 µm, the resistive approximation is accurate below approximately 10 MHz (Kotnik and Miklavčič 2000). Fourth, the media are assumed non-dispersive, so $\sigma_i$ and $\sigma_e$ are independent of frequency and equation (13a) uses a single conductivity value for each medium (Wang et al 2024). For the homogeneous and isotropic media described in section 2.1.1, these assumptions give Laplace’s equation for the intracellular and extracellular potentials at each instant (Krassowska and Neu 1994, Wang et al 2024).

In neuromodulation, the quasistatic approximation is used for waveforms with frequency content below approximately 100 kHz, and the resistive and non-dispersive assumptions are relaxed mainly to evaluate the effect of tissue capacitance (Wang et al 2024). Some TP models have relaxed these two assumptions while retaining the first two, to describe TP at frequencies where capacitive currents in the media are no longer negligible. Kotnik and Miklavčič (2000) assigned permittivities to the cytoplasm and extracellular medium and showed that, above about 10 MHz, the amplification of the applied E-field in the membrane stops decreasing and levels off at a high-frequency plateau. Gimsa and Wachner (2001) also allowed these properties to vary with frequency, so that their solution for ellipsoidal cells applies at higher frequencies.

### *2.6.2. Thin membrane*

The membrane is treated as an interface of negligible thickness, with electrical properties specified by the specific membrane capacitance $C_m$ and resistance $R_m$ (Ying and Henriquez 2007, Wang et al 2018a). The membrane thickness, approximately 5 nm, is much smaller than the cell radius (Kotnik et al 1998). Finite-thickness models instead represent the membrane as a separate shell with its own conductivity and permittivity, allowing calculation of the E-field within the membrane (Kotnik et al 1998, Kotnik and Miklavčič 2000).

### *2.6.3. Cellular compactness and idealized geometry*

Classical analytical TP solutions have predominantly considered compact cellular structures. Compactness can be considered in three related senses: geometrical compactness, whereby the dimensions of the cell are small, morphological compactness, whereby the cell has no branches or processes, and electrotonic compactness, whereby the dimensions of the cell are much smaller than the space constant. Compactness ensures an approximately uniform intracellular potential, which underlies the TP solutions of sections 2.1 to 2.5, whereas idealized cell geometries (e.g. spheres, cylinders and spheroids) and spatially homogeneous membrane properties further facilitate analytical solutions. The underlying quasistatic formulation does not require compactness and applies to extended neurons in three-dimensional models (Joucla et al 2014, Neu 2016). The conventional description of TP as hyperpolarization and depolarization at the anode- and cathode-facing poles, respectively, reflects the compactness inherent to TP and the relatively uniform E-fields considered in classical analytical solutions.

#### *2.6.4. Locally uniform E-field*

The applied E-field can be considered uniform in the vicinity of a cell whose dimensions are small relative to the distance from the electrodes (Krassowska and Neu 1994). Three-dimensional models have examined membrane polarization in non-uniform E-fields. Lee and Grill (2005) derived an analytical solution for a spherical cell stimulated by a monopolar electrode and found greater polarization on the side facing the electrode. The magnitude of $V_m$ predicted under the uniform E-field assumption was within 10% of the non-uniform E-field solution (for electrode distances of more than 13 cell radii).

Neu (2016) derived a time-dependent analytical solution for an infinitely long three-dimensional cylinder stimulated by a monopolar electrode (non-uniform E-field). The time constant of membrane polarization for each spatial mode is given by

$$\frac{1}{\tau} = \frac{1}{\frac{C_m}{k}\left(\frac{B}{\sigma_i} - \frac{C}{\sigma_e}\right)} + \frac{1}{\tau_m}. \quad (17)$$

Here, $k$ is the axial spatial wavenumber and $B$ and $C$ are geometric functions. As in equation (13c), the reciprocal of each aggregate time constant comprises two terms, one determined by membrane capacitance, intracellular and extracellular conductivities and cell geometry, and the other by $\tau_m$.

#### *2.6.5. Isolated cell*

The cell is conventionally assumed to be isolated in an unbounded extracellular medium (Krassowska and Neu 1994). The geometric factor G accounts for distortion of the applied E-field by the cell itself. Neighboring cells also alter extracellular current paths and can increase or decrease TP depending on their arrangement relative to the E-field (Susil et al 1998, Wang et al 2018a). Cell packing can also alter the time course of TP (Agudelo-Toro and Neef 2013).

## 3. The cable equation and its relation to transverse polarization

### *3.1. The cable equation and activating function*

TP solutions may describe the variation of $V_m$ around the membrane of a cell or neuronal compartment, whereas the CE describes membrane polarization along the neuron (Cranford et al 2012, Wang et al 2018a). In the CE, the neuron is represented by a one-dimensional chain of connected compartments, each assigned one intracellular potential $V_i$ and one extracellular potential $V_e$. Axial resistance $R_{ax}$ connects neighboring intracellular nodes, and membrane impedance $Z_m$ connects the intracellular and extracellular nodes of each compartment (figure 3(b)).

CE models commonly assume that the neuron does not distort $V_e$ (the transparent neuron assumption) and that $V_m$ varies only along the neuron (Schnabel and Struijk 2001, Joucla et al 2014). The latter assumption inherently neglects the circumferential variation of $V_m$ described by TP solutions (Wang et al 2018a).

Differences in $V_i$ between neighboring compartments drive axial currents, with the net axial current entering each compartment contributing to changes in $V_m$. For a cylindrical cable with a passive membrane, the CE can be expressed as

$$\tau_m \frac{\partial V_m}{\partial t} + V_m - \lambda^2 \frac{\partial^2 V_m}{\partial z^2} = \lambda^2 \frac{\partial^2 V_e}{\partial z^2}. \quad (18a)$$

$$\lambda = \sqrt{R_m \sigma_i d/4}. \quad (18b)$$

Here, $z$ is the position along the cable, $\lambda$ is the space (length) constant (equation (18b)) for a segment of diameter $d$ and $\tau_m$ is the membrane time constant (equation (13b)). The last term in equation (18a) is the activating function (Rattay 1986, Wang et al 2018a).

Warman et al (1992) showed that the effect of an applied E-field in the CE can be represented by equivalent intracellular current sources. For equal axial resistances between compartment $b$ and neighboring compartments $a$ and $c$, the equivalent intracellular current $I_{int}^b$ is (figure 3(b))

$$I_{int}^b = \frac{V_e^a - 2V_e^b + V_e^c}{R_{ax}}. \quad (19)$$

For equally spaced compartments of identical diameter, inserting equation (19) into the discretized form of equation (18a) yields

$$C_m S \frac{d{V_m}^b}{dt} + \frac{S{V_m}^b}{R_m} - \frac{{V_m}^a - 2{V_m}^b + {V_m}^c}{R_{ax}} = {I_{int}}^b. \quad (20)$$

Here, $S$ is the membrane surface area of compartment $b$. This representation of the activating function provided a means of incorporating extracellular stimulation into numerical implementations of the CE, including widely used compartmental simulators such as NEURON (Hines and Carnevale 1997).

Unlike the analytical TP solutions in sections 2.1 to 2.5, these numerical models can readily incorporate voltage-dependent membrane conductances to simulate action potentials. Moreover, the CE can be readily extended to neurons of arbitrary morphology, with distinct electrical properties assigned to different neuronal compartments (e.g. soma, axon, dendrites), and to networks of interacting neurons. The CE formalism separates the modeling of extracellular electrical stimulation into two independent steps: calculating the E-field in tissue and assigning an extracellular potential to each neuronal compartment, a process simplified by the quasistatic approximation (Wang et al 2024) and the assumption that the neuron does not distort the extracellular potential. The CE computational framework allows models of increasing anatomical and physiological complexity to be developed without revisiting, or even explicitly considering, the underlying electrostatic physics of E-field interaction with cell membranes. These advantages help explain why the CE came to dominate models of neuromodulation.

### *3.1.1. Assumptions of CE and their relation to TP*

The CE shares with TP the same physical assumptions, namely the quasistatic and thin-membrane approximations (sections 2.6.1 and 2.6.2). Conventional CE models also share with classical TP solutions the assumption that distortion of the extracellular potential by neighboring cells is negligible (section 2.6.5), but extend this approximation to neglect distortion by the target neuron itself (the transparent neuron assumption). This additional approximation is not an intrinsic requirement of the CE.

The assumptions of cellular compactness, which is inherent to TP (section 2.6.3), idealized geometry and homogeneous membrane properties conventionally adopted in analytical TP solutions (section 2.6.3) are not required in CE models. Indeed, a principal advantage of the CE is its computational tractability for electrotonically extended neurons of complex morphology and heterogeneous membrane properties. Nonetheless, cellular compactness emerges as a limiting condition of the CE, under which the CE converges to classical TP solutions.

The defining assumption of the conventional CE, not shared by TP, is the one-dimensional reduction of the neuron, whereby a single transmembrane potential is assigned to each cross-section or neuronal compartment. Thus, many of the assumptions conventionally distinguishing TP and CE models reflect the conditions for which their respective solutions were developed, rather than fundamental differences in the underlying biophysical theory.

The one-dimensional reduction was introduced with the first CE models of extracellular stimulation. McNeal (1976) evaluated the assumption of a uniform $V_e$ over the membrane at each node of Ranvier. The model represented a straight myelinated axon with a monopolar electrode positioned 1 mm above a node. Monophasic current pulses of 10 µs to 1 ms were applied in an infinite, isotropic extracellular medium. For a myelinated axon with an outer diameter of 20 µm and a stimulus current of 0.1 mA, McNeal calculated a difference in $V_e$ of 0.334 mV across the node, assuming that the axon did not distort the applied E-field. McNeal justified treating the nodal surface as equipotential because the variation in $V_e$ over the nodal membrane was considered small relative to the potential differences between adjacent nodes. The effect of this approximation on excitation thresholds was not evaluated.

Rattay (1986) subsequently adopted the same approximation, citing McNeal (1976). Later models of extracellular stimulation assigned a single $V_m$ to each neuronal compartment (Rattay 1989, Warman et al 1992, Greenberg et al 1999). Notwithstanding advances in the representation of neuronal morphology and membrane conductances, models of neuromodulation retained the one-dimensional representation (Joucla et al 2014, Aberra et al 2020). Thus, an approximation explicitly considered in a few CE models became an implicit convention.

### *3.1.2. Steady state in the CE*

For a straight axon exposed to a uniform E-field, the activating function and $I_{int}$ are zero at interior compartments, but not at the terminals (Warman et al 1992). Analytical CE solutions have been derived for membrane polarization at axon and dendrite terminals (Tranchina and Nicholson 1986, Rubinstein 1993). For a cable of length L with a passive membrane and sealed terminals exposed to a uniform E-field of magnitude E parallel to the cable, the steady-state polarization at the two terminals (poles 1 and 2) is

$$\begin{cases} V_{\mathrm{m}}^{1} = -E \cdot \lambda \cdot \tanh(L/2\lambda) \\ V_{\mathrm{m}}^{2} = +E \cdot \lambda \cdot \tanh(L/2\lambda) \end{cases}. \qquad (21)$$

For a sufficiently long cable ($L \gg \lambda$), this expression reduces to

$$\begin{cases} V_{\mathrm{m}}^{1} \approx -E \cdot \lambda \\ V_{\mathrm{m}}^{2} \approx +E \cdot \lambda \end{cases}. \qquad (22)$$

Conversely, for an electrotonically compact cable ($L \ll \lambda$),

$$\begin{cases} V_{\mathrm{m}}^{1} \approx -E \cdot L/2 \\ V_{\mathrm{m}}^{2} \approx +E \cdot L/2 \end{cases}. \qquad (23)$$

Equation (22) has the same mathematical form as the steady-state TP solution at the poles before accounting for distortion of $V_e$ (equation (6)), with $\lambda$ replacing d/2. Here, $\lambda$ is a decay length rather than a distance between membrane poles. For neurites longer than approximately $4\lambda$, terminal polarization approaches $E \cdot \lambda$ when the E-field is parallel to the neurite (Plonsey and Altman 1988, Arlotti et al 2012).

Equations (23) and (6) are equivalent where L and d both represent the distance between the membrane poles along the E-field direction. CE equation (23) thus corresponds to steady-state TP along the length of an electrotonically compact cell in the limit $G \rightarrow 1$ (section 2.3).

Since λ or L/2 (for an electrotonically compact cell) is generally much larger than $d$, an E-field parallel to a neurite produces greater polarization at its terminals than an E-field of the same magnitude perpendicular to the neurite. This distinction is a consequence of the E-field direction relative to the cell, not different biophysics (between CE and TP).

In CE models modified to account for TP, the TP contribution is considered only across the cross-section of individual compartments (section 2.5). To restrict TP theory to polarization across the diameter of a neurite is thus to exclude from this formalism the very geometries in which the same biophysical principles predict greater membrane polarization.

A sharp bend in an axon or dendrite produces membrane polarization directly proportional to the E-field, analogous to that at a terminal. Given the diversity of neurites, bends and terminals, any E-field will have a preferential orientation relative to some compartments. This motivated the quasi-uniform E-field assumption (Bikson et al 2013), whereby peak neuronal membrane polarization across a brain region is predicted from the local E-field.

### *3.1.3. Time constants of the CE and their relation to TP*

When $V_m$ is spatially uniform along the cable, the time course of membrane polarization is governed by $\tau_m$ alone (Rall 1969). Spatial variations in $V_m$ introduce an additional contribution from axial currents that reduces the effective time constant of membrane polarization. Because the CE assumes that the neuron does not distort $V_e$ (section 3.1.1), this time constant does not depend on extracellular conductivity, in contrast to $\tau_c$ in TP (equation (13a)).

To illustrate this dependence, consider an infinitely long cable in which the activating function varies spatially as $cos(kz)$, where $k$ is the spatial wavenumber. The effective CE time constant $\tau_{eff}$ is

$$\tau_{eff} = \frac{\tau_m}{1+(\lambda k)^2}. \quad (24)$$

For an infinitely long cylinder stimulated by a monopolar electrode, the corresponding time constant is given by equation (17) (section 2.6.4). For $\lambda k \ll 1$, $\tau_{eff}$ approaches $\tau_m$. As $k$ increases, $\tau_{eff}$ decreases. For example, for $\tau_m = 10$ ms and $\lambda k = 7$ (an activating function with a lobe width of ~$0.45\lambda$), $\tau_{eff}$ is 200 μs, corresponding to a chronaxie of ~140 μs and an effective characteristic frequency $f_{eff} = 1/(2\pi\tau_{eff})$ of ~800 Hz. Equation (24) provides an explanation for experimental observations that the chronaxie of long axon stimulation increases with increasing electrode–axon distance and depends on axon type (Kuhn et al 2009). This dependence has no counterpart in classical TP solutions derived for a uniform E-field.

For an electrotonically compact cable ($L \ll \lambda$) with sealed terminals exposed to a uniform E-field parallel to the cable, the dominant time constant of terminal polarization $\tau_{eff,compact}$ is given by equation (24) with $k = \pi/L$ (Rall 1969):

$$\tau_{eff,compact} \approx \frac{\tau_m}{1+(\pi\lambda/L)^2}. \qquad (25a)$$

By substituting $\lambda$ and $\tau_m$ with equations (18b) and (13b), equation (25a) can be written as

$$\frac{1}{\tau_{eff,compact}} \approx \frac{1}{\tau_{ax}} + \frac{1}{\tau_m}, \qquad (25b)$$

where the axial charging time constant $\tau_{ax}$ is

$$\tau_{ax} = \frac{4C_m L^2}{\pi^2 \sigma_i d}. \qquad (25c)$$

Equation (25b) expresses the effective time constant in terms of two distinct charging time constants, $\tau_m$ and $\tau_{ax}$. Electrotonic compactness ($L \ll \lambda$) implies $\tau_{ax} \ll \tau_m$, such that $\tau_{eff,compact}$ approaches $\tau_{ax}$.

Notably, equation (25b) has the same form as equation (13c) for TP, with $\tau_{ax}$ replacing $\tau_c$. Both $\tau_c$ and $\tau_{ax}$ depend on cell geometry and intracellular conductivity. For a cylindrical neurite with $d$ = 1 µm, $C_m$ = 0.01 F $m^{-2}$ and $\sigma_i$ = 1 S $m^{-1}$, $\tau_{ax}$ ranges from 40 µs to 4 ms as $L$ increases from 0.1 to 1 mm.

For an elongated prolate spheroid with its long axis aligned with the E-field ($G \approx 1$, section 2.3), equation (13a), with $L$ representing the distance between the membrane poles, reduces to

$$\tau_c \approx \frac{LC_m}{2\sigma_i}. \qquad (25d)$$

As in the expression for $\tau_{ax}$ (equation (25c)), $\tau_c$ in this limit depends on intracellular but not extracellular conductivity.

This shared dependence on two charging time constants - the membrane time constant and a time constant determined by cell geometry and media conductivity - further extends to a three-dimensional solution for a non-uniform E-field (section 2.6.4) and the quasi-uniform mirror estimate (section 4.4).

### *3.1.4. Step and sinusoidal responses in the CE*

For a sufficiently long straight neurite ($L \gg \lambda$), the step response at the two terminals (poles 1 and 2) to a uniform E-field parallel to the neurite is

$$\begin{cases} V_{\mathrm{m}}^{1}(t) = -E \cdot \lambda \cdot \left[1 - \mathrm{erfc}\left(\sqrt{t/\tau_{\mathrm{m}}}\right)\right] \\ V_{\mathrm{m}}^{2}(t) = +E \cdot \lambda \cdot \left[1 - \mathrm{erfc}\left(\sqrt{t/\tau_{\mathrm{m}}}\right)\right] \end{cases}, \tag{26a}$$

where $erfc$ is the complementary error function. For a sinusoidal E-field, the steady-state response follows from the solution of Ilmoniemi et al (2016),

$$\begin{cases} V_{\mathrm{m}}^{1}(t) = -E \cdot \lambda \cdot \dfrac{\cos(2\pi f t - \phi_{\mathrm{m}})}{[1 + (f/f_{\mathrm{m}})^2]^{1/4}} \\ V_{\mathrm{m}}^{2}(t) = +E \cdot \lambda \cdot \dfrac{\cos(2\pi f t - \phi_{\mathrm{m}})}{[1 + (f/f_{\mathrm{m}})^2]^{1/4}} \end{cases}, \tag{26b}$$

where $f_m = 1/(2\pi\tau_m)$ and $\phi_m = \frac{1}{2} arctan(f/f_m)$.

Conversely, for an electrotonically compact neurite ($L \ll \lambda$) in a uniform E-field, the whole neurite polarizes with approximately a single time constant, and polarization is largest at the two terminals. The step response at the terminals can be approximated using $\tau_{eff,compact}$ (equation (25a)):

$$\begin{cases} V_{\mathrm{m}}^{1}(t) \approx -E \cdot \dfrac{L}{2} \cdot \left(1 - e^{-t/\tau_{\mathrm{eff,compact}}}\right) \\ V_{\mathrm{m}}^{2}(t) \approx +E \cdot \dfrac{L}{2} \cdot \left(1 - e^{-t/\tau_{\mathrm{eff,compact}}}\right) \end{cases}. \tag{26c}$$

In a sinusoidal E-field, the steady-state response can be approximated as

$$\begin{cases} V_{\mathrm{m}}^{1}(t) \approx -E \cdot \dfrac{L}{2} \cdot \dfrac{\cos(2\pi f t - \phi_{\mathrm{eff,compact}})}{\left[1 + (f/f_{\mathrm{eff,compact}})^2\right]^{1/2}} \\ V_{\mathrm{m}}^{2}(t) \approx +E \cdot \dfrac{L}{2} \cdot \dfrac{\cos(2\pi f t - \phi_{\mathrm{eff,compact}})}{\left[1 + (f/f_{\mathrm{eff,compact}})^2\right]^{1/2}} \end{cases}, \tag{26d}$$

where $f_{eff,compact} = 1/(2\pi\tau_{eff,compact})$ and $\phi_{eff,compact} = arctan(f/f_{eff,compact})$.

For $d = 1$ µm and $L = 100$ µm ($L/\lambda = 0.2$), with $R_m = 1$ $\Omega\ m^2$, $C_m = 0.01$ $F\ m^{-2}$ and $\sigma_i = 1$ $S\ m^{-1}$, $\tau_{eff,compact} \approx 40$ µs ($f_{eff,compact} \approx 4$ kHz). Equations (26c) and (26d) have the same mathematical form as the corresponding TP solutions (equations (15b) and (16b)), with $\tau_{eff,compact}$ replacing $\tau_{TP}$, $G = 1$ and $L$ replacing $d$.

# 4. Integrated theory

## *4.1. Integrated lumped circuit explains ubiquitous emergence and interplay of two time constants*

The common form of the time constants derived from TP and the CE (equations (13c) and (25b)) can be understood from a lumped circuit model (figure 4). We represent the membrane at each pole by a compartment of membrane surface area $S$, with a resistance $R_m/S$ and capacitance $C_m S$ in parallel. For the transmembrane potential at pole 2 ($V_m^1 = -V_m^2$), the circuit gives

$$\tau_{circuit} \frac{dV_m^2}{dt} + V_m^2 = \frac{V_s}{2}\left(1 - \frac{\tau_{circuit}}{\tau_m}\right), \qquad (27a)$$

where $\tau_{circuit}$ is the aggregate time constant of the circuit,

$$\frac{1}{\tau_{circuit}} = \frac{2}{(R_{in}+R_{out})\,C_m S} + \frac{1}{\tau_m}. \qquad (27b)$$

The first term depends on cell geometry and the conductivities of the media, whereas the membrane surface area cancels in the second term, so that equation (27b) has the same form as equations (13c) and (25b). The correspondence between TP and the CE extends to the steady-state polarization at the poles,

$$\begin{cases} V_{\mathrm{m}}^1 = -\dfrac{V_{\mathrm{s}}}{2}\left(1 - \dfrac{\tau_{\mathrm{circuit}}}{\tau_{\mathrm{m}}}\right) \\ V_{\mathrm{m}}^2 = +\dfrac{V_{\mathrm{s}}}{2}\left(1 - \dfrac{\tau_{\mathrm{circuit}}}{\tau_{\mathrm{m}}}\right) \end{cases}. \qquad (28\mathrm{a})$$

The solution of the circuit also gives the step and sinusoidal responses. For a step in $V_s$,

$$\begin{cases} V_{\mathrm{m}}^1(t) = -\dfrac{V_{\mathrm{s}}}{2}\left(1 - \dfrac{\tau_{\mathrm{circuit}}}{\tau_{\mathrm{m}}}\right)\left(1 - e^{-t/\tau_{\mathrm{circuit}}}\right) \\ V_{\mathrm{m}}^2(t) = +\dfrac{V_{\mathrm{s}}}{2}\left(1 - \dfrac{\tau_{\mathrm{circuit}}}{\tau_{\mathrm{m}}}\right)\left(1 - e^{-t/\tau_{\mathrm{circuit}}}\right) \end{cases}. \qquad (28\mathrm{b})$$

For a sinusoidal source potential $V_s cos(2\pi ft)$, the steady-state response is

$$\begin{cases} V_{\mathrm{m}}^1(t) = -\dfrac{V_{\mathrm{s}}}{2}\left(1 - \dfrac{\tau_{\mathrm{circuit}}}{\tau_{\mathrm{m}}}\right)\dfrac{\cos(2\pi ft - \phi_{\mathrm{circuit}})}{[1 + (f/f_{\mathrm{circuit}})^2]^{1/2}} \\ V_{\mathrm{m}}^2(t) = +\dfrac{V_{\mathrm{s}}}{2}\left(1 - \dfrac{\tau_{\mathrm{circuit}}}{\tau_{\mathrm{m}}}\right)\dfrac{\cos(2\pi ft - \phi_{\mathrm{circuit}})}{[1 + (f/f_{\mathrm{circuit}})^2]^{1/2}} \end{cases}, \qquad (28\mathrm{c})$$

where $f_{circuit} = 1/(2\pi\tau_{circuit})$ and $\phi_{circuit} = arctan(f/f_{circuit})$.

Under the transparent neuron assumption of conventional CE models ($G = 1$), the equivalent extracellular resistance is neglected ($R_{out} = 0$). For a neurite of length $L$ aligned with the E-field, $V_s = V_{app} = E \cdot L$. In the electrotonically compact limit ($\tau_{circuit} \ll \tau_m$), equations (28a)–(28c) reduce to

$$\begin{cases} V_{\mathrm{m}}^{1} = -E \cdot \dfrac{L}{2} \\ V_{\mathrm{m}}^{2} = +E \cdot \dfrac{L}{2} \end{cases}, \qquad (29\mathrm{a})$$

$$\begin{cases} V_{\mathrm{m}}^{1}(t) = -E \cdot \dfrac{L}{2} \cdot \left(1 - e^{-t/\tau_{\mathrm{circuit}}}\right) \\ V_{\mathrm{m}}^{2}(t) = +E \cdot \dfrac{L}{2} \cdot \left(1 - e^{-t/\tau_{\mathrm{circuit}}}\right) \end{cases}, \qquad (29\mathrm{b})$$

$$\begin{cases} V_{\mathrm{m}}^{1}(t) = -E \cdot \dfrac{L}{2} \cdot \dfrac{\cos(2\pi f t - \phi_{\mathrm{circuit}})}{[1 + (f/f_{\mathrm{circuit}})^2]^{1/2}} \\ V_{\mathrm{m}}^{2}(t) = +E \cdot \dfrac{L}{2} \cdot \dfrac{\cos(2\pi f t - \phi_{\mathrm{circuit}})}{[1 + (f/f_{\mathrm{circuit}})^2]^{1/2}} \end{cases}. \qquad (29\mathrm{c})$$

Equations (29a)–(29c) have the same mathematical form as the CE solutions for an electrotonically compact neurite (equations (23), (26c) and (26d)) and the corresponding TP solutions (equations (6), (15b) and (16b)) with $G = 1$ and $d$ replacing $L$. More generally, in TP (equation (13c)), the CE (equation (25b)), the 3D solution of Neu (2016) (equation (17)) and, approximately, the quasi-uniform mirror estimate (section 4.4.1), the aggregate time constant combines a geometric time constant and $\tau_m$ as a sum of reciprocals. This correspondence is a result rather than an assumption: each case shares the structure of the circuit in figure 4, in which the membrane capacitance charges through the intracellular and extracellular media while discharging through the membrane resistance.

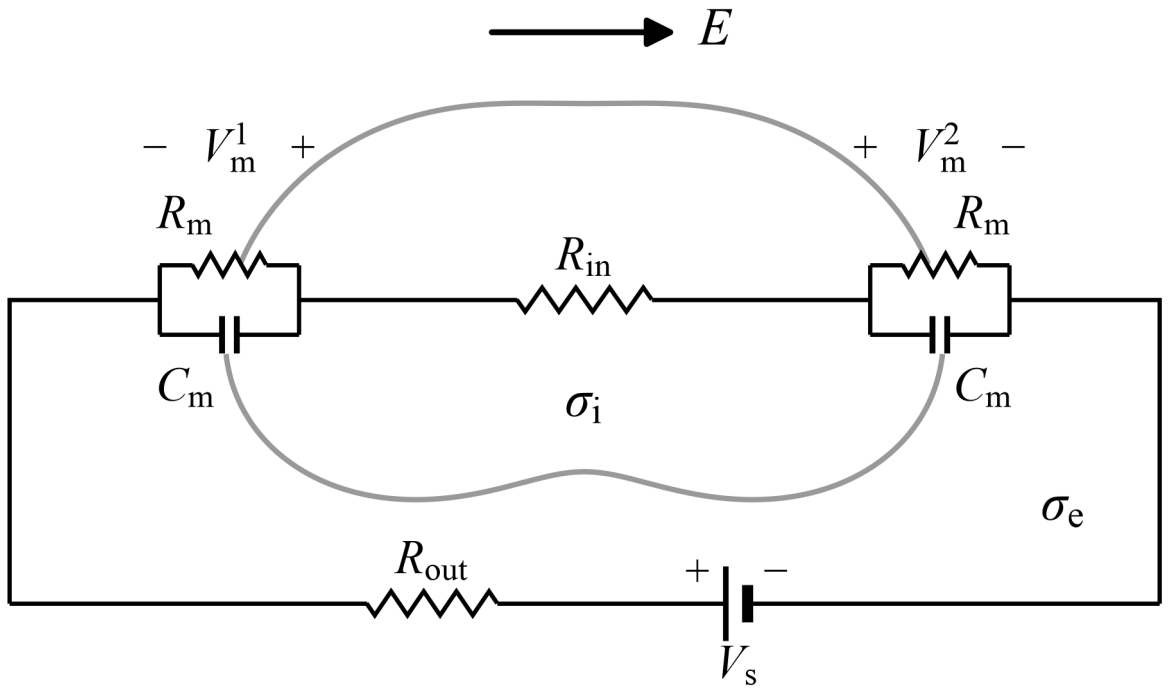

**Figure 4.** Integrated lumped circuit of a cell in an applied E-field of magnitude $E$. The membrane at each pole is represented by the specific membrane resistance $R_m$ and capacitance $C_m$ in parallel. For a compartment of membrane surface area $S$, these correspond to a resistance $R_m/S$ and capacitance $C_mS$. The two compartments are connected in series with the intracellular resistance $R_{in}$ and the equivalent extracellular resistance $R_{out}$. $V_s$ is the equivalent source potential difference and $V_m^1$ and $V_m^2$ are the transmembrane potentials at the two poles.

## *4.2. Special case of modified CE formalism to account for TP*

Several studies have modified the CE to account for TP across individual neuronal compartments. For neuronal processes, this involves coupling two-dimensional TP solutions for their cross-sections to the one-dimensional CE.

Ruohonen et al (1996) modified the activating function to account for transverse E-fields, motivated by muscle responses to magnetic stimulation when the activating function was predicted to be zero. Schnabel and Struijk (2001) found that this modification improved agreement with their three-dimensional solution at large distances. Following the decomposition in section 2.5, Cranford et al (2012) derived a separate activating function for the transverse problem, coupled to the longitudinal problem through membrane ionic current. Meffin et al (2012) represented polarization along the axon with the CE and TP with an ordinary differential equation, comparing predictions with finite-element solutions (Tahayori et al 2012).

Building on Cranford et al (2012), Wang et al (2018a) approximated TP using the steady-state solution of equation (10) rather than solving the time-dependent transverse problem. The mean transmembrane potential $\langle V_m \rangle$ over the membrane surface area S of each compartment is defined as

$$\langle V_{\mathrm{m}} \rangle = \frac{1}{S} \int_S V_{\mathrm{m}} \, \mathrm{d}S. \tag{30}$$

The CE represents $\langle V_m \rangle$ (Wang et al 2018a, 2018b). When the applied E-field is locally uniform and varies on a time scale much longer than the TP time constant, the local $V_m$ for spherical and cylindrical compartments can be approximated as

$$V_{\mathrm{m}}(\theta) \approx \langle V_{\mathrm{m}} \rangle + G \cdot E \cdot \frac{d}{2} \cdot \cos(\theta). \qquad (31)$$

The modified CE calculates total ionic current by integrating local ionic current density over each compartment membrane (Wang et al 2018a). For a uniform, linear membrane, the second term of equation (31) has zero membrane average and does not change total ionic current, so $\langle V_m \rangle$ is the same in the modified CE and the CE. With voltage-dependent membrane conductances, this term can change total ionic current and thereby alter $\langle V_m \rangle$.

Wang et al (2018a, 2018b) used the modified CE to evaluate the contribution of TP to neuronal excitation thresholds. Estimates of excitation thresholds based on peak depolarization of linear membranes predicted a greater influence of TP than models with voltage-dependent membrane conductances (Wang et al 2018a). With monophasic rectangular pulses of 1 µs to 10 ms, comparisons of the CE and modified CE showed that TP lowered excitation thresholds of unmyelinated axons mainly for short pulses and E-fields with low spatial gradients. In uniform E-fields, TP lowered thresholds at axon terminals only for nearly transverse orientations and affected thresholds at bends over a limited range of orientations. With a spherical presynaptic terminal, the effect was greater and extended over a wider range of E-field orientations. For point-source and disk electrodes at distances of 30 µm to 3 cm, TP affected thresholds of unmyelinated axons only for short pulses beyond 10 mm, where predicted thresholds were unrealistically high. In myelinated axons, TP was accounted for only at nodes of Ranvier and reduced thresholds by less than 2% for these electrode configurations (Wang et al 2018a).

For magnetic stimulation of straight unmyelinated axons, accounting for TP substantially lowered predicted excitation thresholds (Wang et al 2018b). With or without accounting for TP, thresholds exceeded the maximum intensity of conventional magnetic stimulators, so the difference would not be expected to matter with current devices. For myelinated axons, whose thresholds fell within the range of these stimulators, TP had little effect. Wang et al (2018b) proposed that excitation by transverse E-fields resulted from axon undulation and other geometrical inhomogeneities.

The approximations underlying the modified CE should be evaluated by comparison with full three-dimensional solutions of membrane polarization. Comparisons of the CE with three-dimensional solutions have considered linear membranes (Schnabel and Struijk 2001, Agudelo-Toro and Neef 2013, Joucla et al 2014, Neu 2016). For an unmyelinated axon with a linear membrane stimulated by a point source, Wang et al (2018a) reported similar membrane polarization predicted by the modified CE and the three-dimensional analytical solution of Neu (2016) at electrode-to-axon distances of 30 µm to 10 mm. For excitation thresholds with voltage-dependent membrane conductances, however, the comparisons were between the CE and the modified CE, not against a three-dimensional model.

## *4.3. Transparent neurons and extracellular potential distortion in TP and the CE*

Distortion of $V_e$ induced by the polarized cell is accounted for in analytical TP solutions through the geometric factor $G$ (sections 2.1.4 to 2.3, figure 1(c)), whereas conventional CE models assume that the neuron does not distort $V_e$ (the transparent neuron assumption, section 3.1). This distinction reflects, at least in part, computational tractability: distortion of $V_e$ was readily incorporated into analytical TP solutions for simple cell geometries in uniform E-fields, but is challenging to calculate for non-uniform E-fields and realistic neuronal morphologies as considered in CE models. The transparent neuron assumption is not an intrinsic requirement of the CE formalism, as distortion of $V_e$ can be calculated numerically before applying the one-dimensional CE (Qi et al 2025). In fact, the transparent neuron assumption is consistent with the analytical solution for an elongated spheroid with its long axis aligned with the E-field, for which $n$ approaches zero and $G$ approaches unity as the aspect ratio increases (equation (11)). Accounting for distortion of $V_e$ by the neuron itself is thus not a fundamental distinction between TP and CE theories.

Both conventional CE models and isolated-cell TP solutions neglect microscopic distortion of $V_e$ by surrounding cellular and vascular structures (section 2.6.5). Recent microscopically realistic models of brain stimulation consider extracellular potential distortion by the target neuron itself and by surrounding microanatomical structures, including other neurons, glia and blood vessels (Qi et al 2025, Weise et al 2025). Conceptually, the extracellular potential can be expressed as

$$V_e(\mathbf{r}) = V_{e,macro}(\mathbf{r}) + \delta V_{e,self}(\mathbf{r}) + \delta V_{e,neighbors}(\mathbf{r}). \quad (32)$$

The latter two terms represent the interacting contributions of the target neuron and surrounding structures to the distortion of the macroscopic extracellular potential. Both contributions can be incorporated into the general mirror formalism (Joucla and Yvert 2009). In the analytical TP solutions presented above, distortion by the cell itself is accounted for through the geometric factor $G$, whereas distortion by neighboring structures may introduce spatial variations in $V_e$ around the cell that cannot generally be captured by a single geometric factor. Accounting for these interactions requires solving the underlying electrical boundary-value problem with the surrounding microanatomy included. Such three-dimensional solutions extend beyond the assumptions of classical TP solutions, as distortion by neighboring structures produces locally non-uniform E-fields at the scale of individual cells (section 2.6.4).

Microscopic distortion of $V_e$ is therefore relevant to both TP and CE models, as it affects the spatial variation of $V_e$ around the membrane of individual compartments that drives TP, and along the neuronal morphology that drives polarization in the CE. The limited consideration of these microscopic interactions in both modeling frameworks leaves open the possibility that accounting for them could alter understanding of the relative contributions of TP and CE polarization to neuromodulation.

### *4.4. Quasi-uniform mirror estimates for realistic compact neuronal morphologies: from CE to TP*

The mirror estimate (Joucla and Yvert 2009), based on cable theory, describes the steady-state distribution of membrane polarization across the distributed morphology of an electrotonically compact neuron:

$$V_m(\mathbf{r}) = \langle V_e \rangle - V_e(\mathbf{r}). \quad (33)$$

Here, $\mathbf{r}$ denotes position on the neuronal membrane and angle brackets denote the membrane surface average. The quasi-uniform assumption (Bikson et al 2013) approximates the E-field as uniform over the spatial extent of a neuron. With the $x$ axis aligned with the E-field (section 2.1.1), the extracellular potential is

$$V_e(\mathbf{r}) = -E \cdot x. \quad (34)$$

Substituting equation (34) into equation (33) gives the quasi-uniform mirror estimate (Zannou et al 2025):

$$V_m(x) = E \cdot (x - \langle x \rangle). \quad (35)$$

Regardless of the complexity of the neuronal morphology, the spatial distribution of membrane polarization thus reduces to a linear function of a single coordinate, $x$. For a symmetric neuronal morphology of extent $L$ along the E-field direction, setting the origin at its center gives $\langle x \rangle = 0$, with the two extremities at $x = -L/2$ and $x = +L/2$ (figure 5). The polarization at these extremities is

$$\begin{cases} V_{\mathrm{m}}^{1} = -E \cdot L/2 \\ V_{\mathrm{m}}^{2} = +E \cdot L/2 \end{cases}. \quad (36)$$

Equation (36) has the same mathematical form as the steady-state TP solution at the poles before accounting for distortion of $V_{\mathrm{e}}$ by the cell itself (equation (6), figure 1(b)), the CE solution for a sealed, electrotonically compact neurite (equation (23)), and the corresponding lumped circuit solution (equation (29a)). In each case, steady-state polarization at the two extremities converges to ±EL/2, where L represents the spatial extent along the E-field direction, corresponding to d in TP theory.

The convergence of these independently derived expressions (equations (6), (23), (29a) and (36)) reflects the same underlying biophysics. In the electrotonically compact limit, the intracellular potential is uniform and equals the membrane surface average of $V_e$ (section 2.1.3). Under the assumptions of the quasi-uniform mirror estimate (equation (35)), the polarization principle underlying steady-state TP across an individual neuronal compartment thus extends even to the distributed morphology of an electrotonically compact neuron.

Although d in TP theory typically represents a small dimension, such as the diameter of an axon or spherical cell, and L in the quasi-uniform mirror estimate typically represents the extended length of a neuron, the same linear relationship between E-field strength, spatial extent and resulting membrane polarization applies across these scales in the electrotonically compact limit.

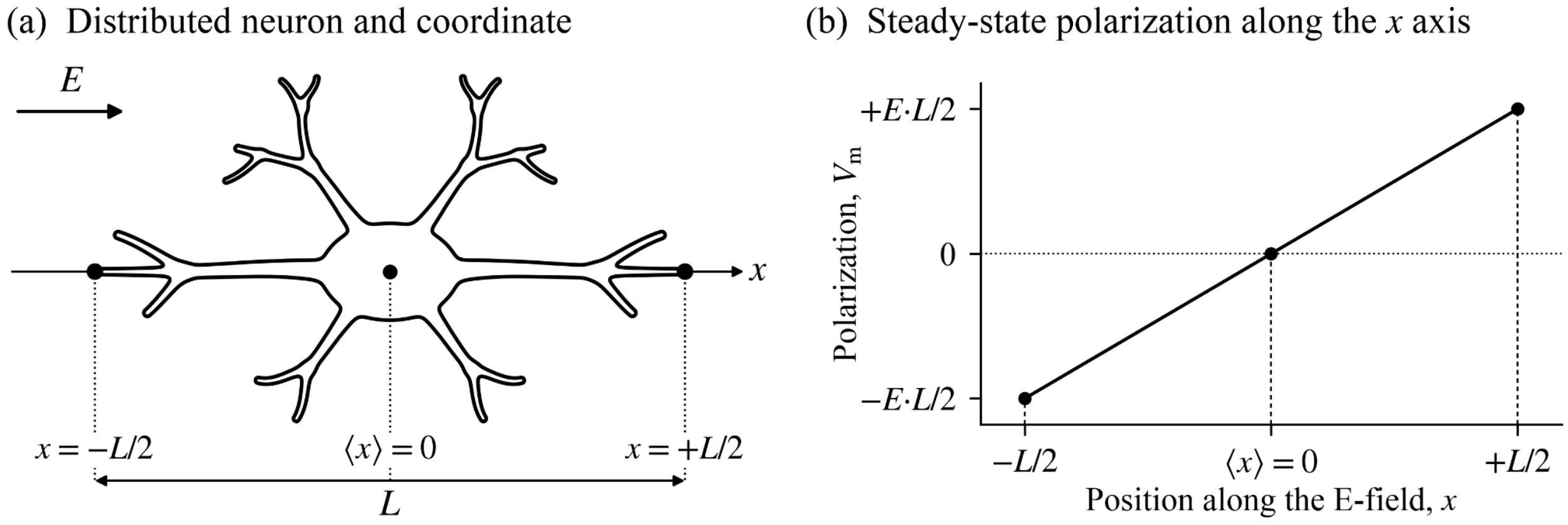

**Figure 5. Quasi-uniform mirror estimate of steady-state membrane polarization in an electrotonically compact neuron.** (a) A symmetric, distributed neuronal morphology exposed to a uniform E-field of magnitude $E$ along the $x$ axis. The origin is set at the membrane surface average position, $\langle x \rangle = 0$, and the neuronal extremities are separated by a distance $L$. (b) Steady-state membrane polarization as a function of position along the $x$ axis (equation (35)). Despite the complexity of the neuronal morphology, $V_m$ varies linearly with $x$, with peak hyperpolarization and depolarization of $-E \cdot L/2$ and $+E \cdot L/2$, respectively. This polarization distribution has the same mathematical form as the steady-state TP solution before accounting for extracellular potential distortion (equation (6), figure 1(b)).

### *4.4.1. Time dependence of the quasi-uniform mirror estimate*

We extend the quasi-uniform mirror estimate (equation (35)) to time-dependent polarization by deriving a geometric time constant $\tau_{neuron}$, analogous to $\tau_c$ in TP and $\tau_{ax}$ in the CE:

$$\tau_{neuron} = \frac{C_m}{\sigma_i} \cdot \frac{\langle q^2/(AP) \rangle}{\langle (x - \langle x \rangle)^2 \rangle}. \qquad (37)$$

Here, $A(z)$ and $P(z)$ are the cross-sectional area and membrane surface area per unit length along a neurite, respectively, and $q(z)$ is the membrane surface integral of $x - \langle x \rangle$ distal to $z$. The aggregate time constant $\tau_{mirror}$ depends on both $\tau_{neuron}$ and $\tau_m$:

$$\frac{1}{\tau_{mirror}} \approx \frac{1}{\tau_{neuron}} + \frac{1}{\tau_m}. \qquad (38)$$

Equation (38) has the same mathematical form as the aggregate time constants of TP (equation (13c)), the CE (equation (25b)) and the lumped circuit (equation (27b)). In fact, under specific geometric assumptions, these time constants are equivalent. For the two-compartment circuit in figure 4, the discrete form of equation (37) yields $\tau_{neuron} = R_{in}C_mS/2$, such that equations (38) and (27b) are equivalent for $R_{out} = 0$. For a spherical cell or an infinitely long cylindrical cell in a transverse E-field, equation (37) yields

$$\tau_{neuron} = \frac{d}{2} \cdot \frac{C_m}{\sigma_i}, \qquad (39a)$$

which is equivalent to $\tau_c$ (equation (13a)) when extracellular resistance is neglected, consistent with the transparent neuron assumption. For a cylindrical neurite of length $L$ aligned with the E-field, equation (37) yields

$$\tau_{neuron} = \frac{2C_mL^2}{5\sigma_i d} = \frac{\pi^2}{10}\tau_{ax} \approx \tau_{ax}. \qquad (39b)$$

For a step in a uniform E-field applied to an electrotonically compact neuron with a homogeneous passive membrane, the membrane polarization is expressed as

$$V_m(x, t) \approx E \cdot (x - \langle x \rangle) \cdot \left(1 - e^{-t/\tau_{mirror}}\right). \qquad (40a)$$

For a sinusoidal E-field, the steady-state response is

$$V_m(x, t) \approx E \cdot (x - \langle x \rangle) \cdot \frac{cos(2\pi f t - \phi_{mirror})}{\left[1 + (f/f_{mirror})^2\right]^{1/2}}, \qquad (40b)$$

where $f_{mirror} = 1/(2\pi\tau_{mirror})$ and $\phi_{mirror} = arctan(f/f_{mirror})$.

Equations (40a) and (40b) have the same mathematical form as the solutions derived from the lumped circuit model (equations (29b) and (29c)). The convergence of TP and CE solutions for steady-state further extends to time-dependent membrane polarization of a distributed neuron morphology (approximately, for an electrotonically compact neuron).

For neurons with homogeneous passive membrane properties, the time constants governing E-field-induced membrane polarization are shorter than $\tau_{\mathrm{m}}$ (Svirskis et al 1997). As illustrated by the lumped circuit (figure 4), this follows from the additional resistive pathway through the intracellular and extracellular media, which reduces the effective resistance seen by the membrane capacitance.

In the quasi-uniform mirror estimate (equations (40a) and (40b)), the time course of membrane polarization throughout the neuron is approximated by a single aggregate time constant, $\tau_{mirror}$. However, even in an electrotonically compact neuron, an applied E-field can simultaneously polarize segments of different spatial extents. The TP-like polarization of each segment develops with its own time constant and persists for the duration of the pulse.

### *4.5. Unified theory of spatiotemporal neuronal polarization: superposition of TP-like responses across spatial scales*

An individual neuron can polarize over multiple spatial scales, with polarizing segments ranging in extent from the diameter of a neurite or soma, through portions of the dendritic tree, to the entire neuronal morphology. These segments can overlap, with smaller segments forming part of larger segments. The resulting membrane polarization at any location can be understood as the superposition of contributions from segments of different spatial extents. The polarization response of each segment, and thus its contribution to the overall membrane polarization, is characterized by both a steady-state amplitude and a charging time constant.

As established above for TP and the CE, smaller spatial dimensions generally favor faster polarization but smaller steady-state amplitudes, whereas larger spatial dimensions favor slower polarization but greater steady-state amplitudes for a given E-field. These two relationships shape the spatial and temporal evolution of membrane polarization during electrical stimulation. At the onset of stimulation, polarization develops rapidly over small spatial scales. With increasing pulse duration, progressively more extended contributions develop and, by virtue of their potentially greater polarization amplitudes, may dominate the overall membrane polarization (figure 6). Conversely, increasing stimulation frequency favors more localized polarization across smaller segments, generally with a corresponding reduction in peak membrane polarization.

For example, optical measurements during 2 µs pulses demonstrated rapid and highly localized polarization across opposing regions of the soma and neurites (Semenov et al 2025). In contrast, optical measurements during sustained (DC) stimulation demonstrated polarization extending across the somatodendritic axis (Bikson et al 2004) and distributed neuronal morphology, including axonal processes (Aberra et al 2026), developing over milliseconds. Across these studies, polarization developed between opposing regions of the neuron along the E-field direction but with vastly different spatial and temporal scales. Our theory accounts for these observations through the preferential contribution of smaller segments during short pulses and progressively larger segments with increasing pulse duration. The same considerations apply to intermediate pulse durations, including those used in TMS.

Polarization contributions from overlapping segments with different spatial extents and charging time constants may reinforce or oppose one another at a given membrane location. Such superposition can account for the distinct fast and slow components of dendritic polarization and the displacement of the zero-polarization point during sustained DC stimulation (Bikson et al 2004, Akiyama et al 2011, Cavarretta et al 2014). Indeed, removing distal dendrites attenuated biphasic polarization in more proximal dendrites (Akiyama et al 2011). Even with homogeneous passive membrane properties, such superposition can explain frequency resonance at specific membrane locations during AC stimulation (Aspart et al 2018).

For a passive neuron, membrane polarization at any location is given by the difference between a spatially weighted average of the extracellular potential and its local value. For a step E-field applied to an initially unpolarized neuron,

$$V_m(\mathbf{r}, t) = \langle V_e \rangle_{\mathbf{r},t} - V_e(\mathbf{r}). \quad (41a)$$

Under the quasi-uniform assumption (equation (34)),

$$V_m(\mathbf{r}, t) = E \cdot [x - \langle x \rangle_{\mathbf{r},t}]. \quad (41b)$$

Equation (41b) generalizes the quasi-uniform mirror estimate (equation (35)) by allowing the weighted average membrane position to depend on both location and time. The contributions of neighboring and more distant neuronal compartments to this average depend on their electrical coupling and the temporal characteristics of stimulation. Svirskis et al (1997) derived an explicit frequency-dependent expression for the contributions of individual dendritic segments to somatic polarization in neurons with distributed morphologies (their equation (3)). Here, we consider a formulation that makes explicit the relationship between the spatial extent, amplitude and time constant of each polarization contribution.

The individual contributions to membrane polarization can be represented mathematically by spatial modes. Each spatial mode describes a pattern of polarization across electrically connected regions of the neuron, ranging from local variations along individual neurites to polarization extending across the entire cell, with a single characteristic time constant governing its contribution to $V_m$. In this sense, the polarizing segments introduced above represent overlapping spatial patterns of polarization whose boundaries need not coincide with anatomical compartment boundaries.

For example, a straight neurite of length $L$ with sealed terminals supports polarization across its full length as well as polarization over progressively shorter spatial scales $L/n$. The corresponding geometric time constants are

$$\tau_{g,n} = \frac{4C_m}{\pi^2 \sigma_i d} \cdot (L/n)^2. \quad (42a)$$

The fundamental spatial mode ($n = 1$) corresponds to polarization across the full length of the neurite. Higher spatial modes have geometric time constants equivalent to those of shorter neurites of length $L/n$. Thus, even a single neurite simultaneously supports polarization over multiple spatial scales, with polarization at smaller spatial scales developing more rapidly.

More generally, for a neuron with distributed morphology and homogeneous passive membrane properties, each spatial mode is characterized by a geometric time constant $\tau_{g,n}$ determined by neuronal morphology, intracellular conductivity and membrane capacitance. As established for TP (equation (13c)), the CE (equation (25b)) and the lumped circuit (equation (27b)), the aggregate time constant combines the membrane and geometric time constants through the sum of their reciprocals,

$$\frac{1}{\tau_n} = \frac{1}{\tau_m} + \frac{1}{\tau_{g,n}}. \quad (42b)$$

For a step E-field, the resulting membrane polarization at any location is the superposition of the individual polarization contributions,

$$V_m(\mathbf{r}, t) = E \cdot \sum_n \ell_n(\mathbf{r}) \cdot [1 - e^{-t/\tau_n}]. \quad (43)$$

Here, $\ell_n(\mathbf{r})$ is the signed steady-state polarization distance associated with each spatial mode,

$$\ell_n(\mathbf{r}) = x_n(\mathbf{r}) \cdot \frac{\tau_n}{\tau_{g,n}}, \quad (44)$$

where $x_n(\mathbf{r})$ represents the contribution of each nonuniform spatial mode to the membrane position projected along the E-field direction.

For a sinusoidal E-field of angular frequency $\omega$, the corresponding complex steady-state polarization is

$$\tilde{\mathrm{V}}_m(\mathbf{r}, \omega) = E \cdot \sum_n \frac{\ell_n(\mathbf{r})}{1 + j\omega\tau_n}. \quad (45)$$

Equations (43) and (45) establish how stimulus duration and frequency determine the relative contributions of different spatial scales to neuronal polarization. The initial rate of polarization associated with each contribution is proportional to $\ell_n/\tau_n$, whereas its steady-state amplitude is proportional to $\ell_n$. Consequently, a contribution with a relatively small steady-state polarization amplitude can dominate the initial response if its charging time constant is sufficiently short. With increasing pulse duration, slower contributions with larger steady-state amplitudes can progressively dominate the response. An analogous transition occurs with decreasing stimulation frequency.

Remarkably, each individual contribution in equations (43) and (45) has the same mathematical form as the step and sinusoidal responses established for TP (equations (15b) and (16b)), with a characteristic polarization distance and an aggregate time constant combining membrane and geometric contributions (equation (13c)). Thus, the polarization of a neuron with distributed morphology can be expressed as a superposition of polarization responses sharing the mathematical structure of TP.

In the electrotonically compact limit, $\tau_{g,n} \ll \tau_m$, such that $\tau_n$ approaches $\tau_{g,n}$ and $\ell_n(\mathbf{r})$ approaches $x_n(\mathbf{r})$. At steady state, summation over all nonuniform spatial modes gives

$$V_m(\mathbf{r}) = E \cdot \sum_n x_n(\mathbf{r}) = E \cdot (x - \langle x \rangle), \quad (46)$$

recovering the quasi-uniform mirror estimate (equation (35)).

The biophysical principles underlying TP across an individual neuronal compartment thus extend to polarization across multiple spatial and temporal scales of a neuron with distributed morphology. The same membrane region can participate simultaneously in rapid, local polarization and slower polarization extending across the neuronal morphology. The relative expression of these contributions depends on both neuronal morphology and the temporal characteristics of stimulation.

For neurons with distributed morphologies, individual segments can polarize approximately independently for short pulses. With increasing pulse duration, these local polarizations converge toward the spatial distribution predicted by the quasi-uniform mirror estimate in the electrotonically compact limit (figure 6).

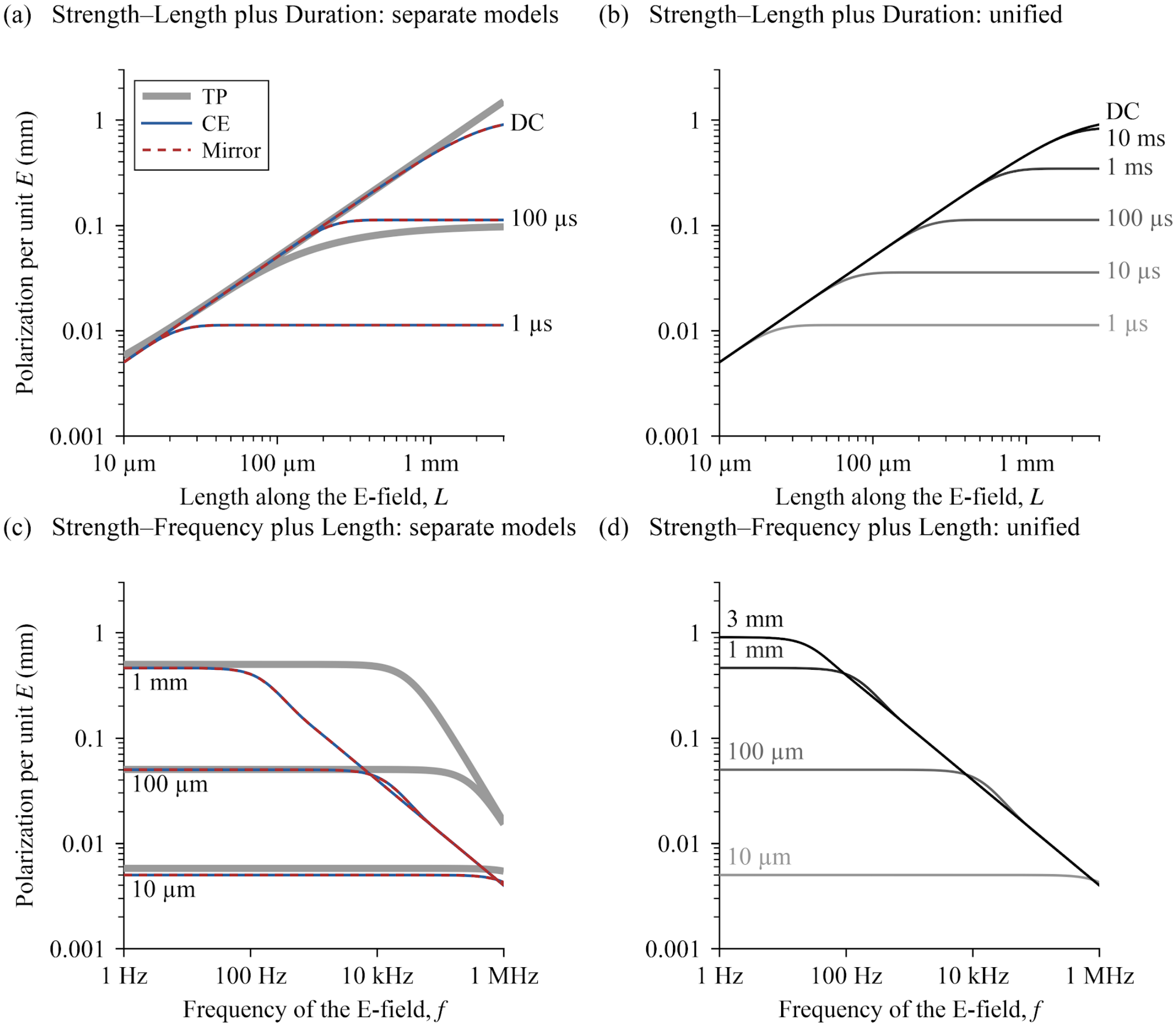

**Figure 6. Strength–length and strength–frequency relations for membrane polarization in a uniform E-field parallel to a neurite.** Peak membrane polarization per unit E-field as a function of (a), (b) neurite length for different pulse durations and (c), (d) E-field frequency for different neurite lengths. (a), (c) Predictions of TP for a prolate spheroid (thick gray), the CE (blue) and the mirror estimate (red dashed). For a straight neurite with sealed terminals, the CE and the mirror estimate coincide. (b), (d) Corresponding predictions of the unified framework.

## Conflict of interest

The City University of New York holds patents on brain stimulation with M Bikson as an inventor. M Bikson has equity in Soterix Medical Inc. M Bikson consults, provides expert witness support, has received grants, has assigned inventions, and/or has served on the scientific advisory boards of SafeToddles, Zabara Family Foundation, Boston Scientific, GlaxoSmithKline, Biovisics, Axonics, Mecta, Lumenis, Halo Neuroscience, Wave Neuroscience, Google-X, i-Lumen, Humm, Allergan (AbbVie), Apple, Ybrain, Ceragem, Ceragem Clinical and Remz. S Osorio Jurado and B Wang declare no relevant conflict of interest.